\documentclass[galaxies,article,accept,moreauthors]{Definitions/mdpi} 

\firstpage{1} 
\pubvolume{14}
\issuenum{6}
\articlenumber{115}
\pubyear{2026}
\copyrightyear{2026}
\externaleditor{ } 
\datereceived{17 July 2026} 
\daterevised{6 November 2026} 
\dateaccepted{10 November 2026} 
\datepublished{11 December 2026} 

\newcommand{\EQ}{\begin{equation}}
\newcommand{\EN}{\end{equation}}
\newcommand{\EQA}{\begin{eqnarray}}
\newcommand{\ENA}{\end{eqnarray}}
\newcommand{\Eqs}[2]{Equations (\ref{#1}) and (\ref{#2})}
\newcommand{\mrho}{\overline{\rho}}
\newcommand{\vrms}{v_{\rm rms}}

\newcommand{\brms}{B_{\rm rms}}
\newcommand{\vv}{\mbox{\boldmath $v$} {}}
\newcommand{\ww}{\mbox{\boldmath $w$} {}}
\newcommand{\kk}{\mbox{\boldmath $k$} {}}
\newcommand{\BB}{\mbox{\boldmath $B$} {}}
\newcommand{\EE}{\mbox{\boldmath $E$} {}}
\newcommand{\SSS}{\mbox{\boldmath $S$} {}}
\newcommand{\K}{\,{\rm K}}
\newcommand{\nG}{\,{\rm nG}}

\newcommand{\mkG}{\,\upmu{\rm G}}

\def\Pm{P_{\rm m}}

\def\Rm{{\rm Re}_{M}}

\def\Rey{{\rm Re}}

\newcommand{\G}{\,{\rm G}}

\newcommand{\g}{\,{\rm g}}
\newcommand{\s}{\,{\rm s}}
\newcommand{\cm}{\,{\rm cm}}
\newcommand{\cmcube}{\,{\rm cm^{-3}}}

\newcommand{\pc}{\,{\rm pc}}
\newcommand{\kpc}{\,{\rm kpc}}

\newcommand{\yr}{\,{\rm yr}}
\newcommand{\Myr}{\,{\rm Myr}}
\newcommand{\Gyr}{\,{\rm Gyr}}
\newcommand{\erg}{\,{\rm erg}}

\newcommand{\msol}{\,M_{\odot}}
\newcommand{\kms}{\,{\rm km\,s^{-1}}}

\newcommand{\cmn}{\,{\rm cm^{-3}}}

\Title{Magnetic Field Amplification and Statistical Properties in Supernova-Driven Turbulence}

\Author{Ameya Uday Nagdeo $^{1,2,}$*\orcidA{} and Sharanya Sur $^{1,2}$\orcidB{}}

\AuthorNames{Ameya Uday Nagdeo and Sharanya Sur}

\address{%
$^{1}$ \quad Indian Institute of Astrophysics, 2nd Block, Koramangala, Bangalore 560034, India; sharanya.sur@iiap.res.in 
\\
$^{2}$ \quad Affiliated to Pondicherry University,  R.V. Nagar, Kalapet, Puducherry 605014, India}

\corres{Correspondence: {ameya.nagdeo@iiap.res.in}}

\abstract{
The amplification and saturation of small-scale magnetic fields in supernova (SN)-driven turbulence are central to understanding the magnetised multiphase interstellar medium (ISM). We present three-dimensional magnetohydrodynamic simulations in a $(256\,{\rm pc})^3$ periodic domain with radiative cooling, comprising five ideal-MHD runs at $256^3$ resolution, spanning SN rates and ambient densities, and two higher-resolution ($400^3$) ideal and non-ideal runs. We show that magnetic amplification cannot be characterised by a single kinematic growth rate, especially under vigorous SN driving. Magnetic energy 
saturates below equipartition, with rms fields of 0.2--1$\upmu{\rm G}$. Increasing SN activity raises the hot-gas volume filling fraction from $\sim 2\%$ to near-unity. Normalised velocity and magnetic-field strength PDFs develop extended tails, while component PDFs exhibit non-Gaussian heavy tails. Stronger driving enhances magnetic intermittency, producing rare, intense fields in cold and warm gas. In higher-resolution runs, hot gas exhibits the broadest velocity PDFs, whereas strong-field tails favour cold gas in ideal MHD and hot gas in non-ideal MHD. We find predominantly solenoidal turbulence at intermediate 
SN rates, becoming increasingly compressive with reduced normalised vorticity under stronger driving. In vigorously driven runs, velocity spectra approach $k^{-2}$, while density-weighted kinetic-energy spectra favour $k^{-5/3}$. The outer scale of turbulence spans $\sim$60--170$\,{\rm pc}$ while the magnetic integral scale remains smaller than the velocity integral scale across all runs.}


\begin{document}


\section{Introduction}
\label{Sec:intro}

\textls[-15]{Magnetic fields are a dynamically important constituent of the interstellar medium (ISM), with typical strengths of a few $\upmu{\rm G}$ in nearby spiral galaxies and even stronger fields in starburst systems \citep{HBKD11, Beck15, VanEck+15, Beck+19}. They influence a wide range of astrophysical processes, including the dynamical evolution of the multiphase ISM, the propagation and confinement of cosmic rays, the star-formation rate in molecular clouds, and the launching of galactic winds and fountains \citep{F01,FK12, Shuku+17}. 
In the ISM, turbulence is driven predominantly by stellar feedback, with supernova (SN) explosions providing the principal source of kinetic energy over scales of tens to hundreds of parsecs \citep{ES04}. Unlike the homogeneous, statistically stationary forcing employed in idealised turbulence simulations,} SN driving naturally generates a multiphase medium containing strong shocks, expanding shells, and hot cavities \citep{Balsara+04, JM06, Hill+12, Gatto+15, 
KO15a}. These characteristics may substantially modify the efficiency of field amplification, the balance between compressive and solenoidal motions, and consequently affect the evolution of magnetic fields.

Magnetic fields in spiral galaxies comprise both coherent large-scale (ordered on few $\kpc$ scales) and turbulent small-scale (ordered on $\sim100\pc$ scale) components whose strength is typically comparable to, and often exceeds, that of the ordered field \citep{SS21}. Both the large- and small-scale fields are thought to be generated and maintained by physically distinct, albeit related, turbulent dynamo mechanisms. The large-scale field coherent on scales much larger than the energy-carrying scale of turbulence is maintained by a {\it Mean-field galactic dynamo}, while small-scale magnetic fields, coherent on scales 
smaller than the energy-containing scale of turbulence, are generated and maintained by {\it Fluctuation/Small-scale dynamo} action \citep{K68,KR80,Rincon19,SS21}. 

Over the past two decades, considerable progress has been made in understanding the evolution of large-scale magnetic fields through both local ISM simulations and global simulations of galactic discs (e.g.,
 \citep{GEZR08, Gent+13b, PS13, BGE15, Butsky+17}). These studies have established that SN-driven turbulence, together with rotation and stratification, generates large-scale magnetic fields whose properties broadly resemble those observed in nearby spiral galaxies.
Unlike mean-field galactic dynamos, fluctuation dynamos generating small-scale magnetic fields in the ISM do not require differential rotation or density stratification. However, systematic investigations of the amplification, 
saturation, and statistical properties of such dynamo-generated fields in SN-driven turbulence have only recently begun to receive attention \citep{Gent+21,Gent+23,Gent+26}. Idealised simulations 
in an isothermal setting show that in compressible flows, the dynamo operates through a 
combination of random stretching and compression of magnetic field lines by turbulent 
motions and can amplify extremely weak seed fields exponentially on timescales comparable 
to the turbulent eddy turnover time \citep{SS24, NSV26}. The aforementioned studies
of small-scale dynamo action in SN-driven turbulence have investigated in detail the 
growth rates and saturation levels for varying supernova rates, their dependence on 
numerical resolution, explicit dissipation, magnetic Reynolds and Prandtl number, and the 
degree to which the turbulent motions are solenoidal or irrotational in the different phases. 
While these studies provide valuable insights into dynamo amplification and saturation, 
here we seek to address complementary questions concerning the statistical nature and 
characteristic spatial scales of the velocity and magnetic fields produced by SN-driven 
turbulence. In particular, using controlled numerical experiments, we explore the extent to 
which these fields are non-Gaussian and intermittent, how their statistical properties vary 
with SN driving and between different thermal phases, and how their energy is distributed 
across spatial scales. A systematic characterisation of these properties in SN-driven turbulence is observationally relevant since the statistical properties of small-scale magnetic fields may directly influence the observed Faraday rotation and synchrotron emission, as well as depolarisation effects (e.g., \citep{SBS21,BS21}). {Understanding these properties is therefore} essential for interpreting current and forthcoming radio observations, particularly with facilities such as the Square Kilometer Array \citep{Ma+26}.

As a first step, we investigate these questions using numerical simulations of SN-driven 
turbulence in the absence of differential rotation and vertical stratification. To this end, we 
have developed and implemented a new SN-feedback module within the 
PLUTO\endnote{\url{https://plutocode.ph.unito.it/}.} code  \citep{Mignone+07}, incorporating 
localised energy and mass injection together with a time-dependent non-equilibrium radiative 
cooling prescription appropriate for the multiphase ISM. Using this framework, we explore 
how changes in the SN driving rate and ambient density influence the multiphase structure 
and the statistical properties of the resulting velocity and magnetic fields.
Beyond following the evolution of the relevant energy densities, we characterise the 
statistical properties of the turbulent fields during the saturated phase of the magnetic-energy
evolution. The density statistics are quantified using probability distribution functions
(PDFs), while the velocity and magnetic field statistics are characterised more extensively 
through their PDFs, power spectra, and characteristic integral scales. In particular, we show 
that the density-weighted spectrum provides a complementary view of the turbulence by giving 
greater weight to the denser gas than the unweighted velocity spectrum, while the scale-weighted 
magnetic spectrum, $kE_{\rm m}(k)$, can be used to identify the scales contributing most 
strongly to the magnetic energy. We further examine how the balance between solenoidal 
and compressive motions changes with SN driving, using both the velocity and density-weighted 
velocity fields. Finally, we perform two higher-resolution simulations at $400^3$, one in the 
ideal-MHD limit and the other including explicit viscosity and resistivity.

The paper is organised as follows. In Section \ref{sec:num_implement}, we outline 
the numerical methodology, including the MHD equations, SN feedback implementation, radiative cooling prescription, and the suite of ideal and non-ideal MHD simulations. In Section \ref{sec:results_id}, we present the results from the ideal-MHD simulations, focusing on the evolution of the turbulent and magnetic energy densities, three-dimensional volume rendering, the statistical properties of the density, velocity, and magnetic fields, and their power spectra and characteristic scales of turbulence. This is followed by an 
investigation of two higher-resolution simulations in Section \ref{sec:nid_setup}, comprising 
an ideal MHD run and another non-ideal MHD run. The former is intended to examine the resolution dependence of the results obtained from a fiducial simulation, while the latter investigates SN-driven multiphase turbulence and magnetic field amplification in the presence of explicit viscosity and magnetic diffusivity.
Finally, we summarise our principal conclusions in Section \ref{sec:conclude} 
and discuss their implications for the evolution of magnetic fields in SN-driven turbulence. Additional details concerning the validation of the SN injection scheme and the derivation of the scaling relations used to motivate our choice for the initial volumetric ambient density and SN rate are presented in the appendices.

\section{Numerical Implementation} 
\label{sec:num_implement}
\unskip

\subsection{Basic Equations and Initial Conditions}
\label{sec:init_cond}

We solve the equations of (non)-ideal magnetohydrodynamics (MHD) using PLUTO
 code \citep{Mignone+07}. It is a modular, high-order Godunov-type finite-volume 
framework specifically designed for compressible astrophysical flows. Specifically, we evolve the following system of equations,
\begin{align}
    & \dfrac{\partial \rho}{\partial t} + \nabla\cdot(\rho\vv) = \Tilde{\rho}_{SN}, \label{eq:ce} \\
    & \dfrac{\partial (\rho \vv)}{\partial t} + \nabla \cdot \left[ \rho \vv \otimes \vv - \BB \otimes \BB + I \left( p + \frac{B^2}{2} \right) \right] 
    = \nabla \cdot (2 \nu \rho \SSS), \label{eq:ns}\\
    & \dfrac{\partial \BB}{\partial t} - \nabla \times (\vv\times \BB) = \eta\nabla^{2}\BB, \label{eq:ie}\\
    & \dfrac{\partial}{\partial t} \left(\rho e + \frac{\rho v^2}{2} + \frac{B^2}{2} \right) + \nabla \cdot\left[\left(\rho e + \frac{\rho v^2}{2} + p \right) \vv \right] - \nabla \cdot\left[(\vv \times \BB) \times \BB \right] \nonumber \\ 
    & \qquad \qquad \qquad = -\Tilde{\Lambda} + \Gamma_{\rm SN} + \nabla\cdot\left[2 \nu \rho (\vv \cdot \SSS) \right] - \nabla\cdot\left[\eta(\nabla\times \BB)\times \BB \right], 
    \label{eq:en}
\end{align}
where $\rho$ denotes the gas density, $\vv$ the velocity field, $p$ the thermal 
pressure, $e$ the specific internal energy, and $\BB$ is the magnetic field. 
Furthermore, $S_{ij} = (1/2)[v_{i,j} + v_{j,i}  -(2/3)\delta_{ij}\partial_{k}v_{k}]$ 
is the traceless rate of strain tensor and $\nu$ and $\eta$ are coefficients of 
viscosity and magnetic resistivity, respectively. Both $\nu$ and $\eta$ are 
assumed to be constant. Equation (\ref{eq:ce}) describes 
mass conservation with an SN ejecta mass source term, $\Tilde{\rho}_{SN}$. 
Equations (\ref{eq:ns}) and (\ref{eq:ie}) govern momentum and magnetic 
field evolution, respectively, while Equation (\ref{eq:en}) evolves the total 
energy density, including radiative cooling and SN energy injection.

\begin{figure}[H]

\includegraphics[width=0.8\textwidth]{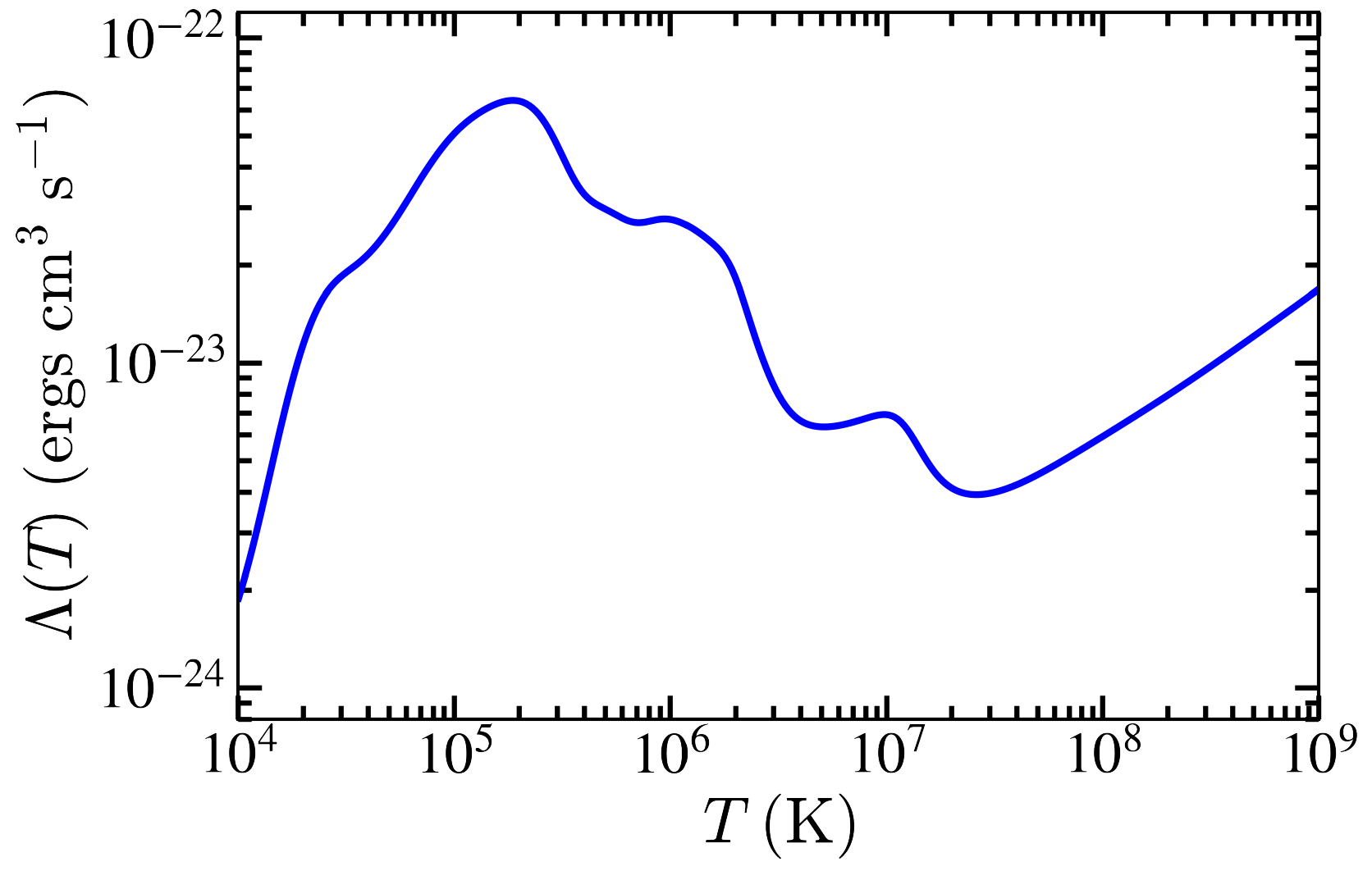}
\caption{Time-dependent non-equilibrium (NEQ) cooling function adopted in our 
simulations \citep{Sutherland+18}. The cooling rate is tabulated 
over the temperature range $10^{4}\K \leq T \leq 10^{9}\K$. The rapid increase in 
cooling efficiency around $T\sim10^{5}\K$ and the decline towards $10^{4}\K$ 
determine the transition from hot, shock-heated gas to cooler phases of the 
SN-driven ISM.}
\label{fig:NEQcool}
\end{figure}

\textls[-20]{We implement SN feedback through localized mass and energy 
source terms, $\Tilde{\rho}_{\rm SN}$ and $\Gamma_{\rm SN}$, which contribute 
only at the time of an SN explosion to inject the ejecta mass and thermal energy 
described in Section \ref{sec:SN_inj}. Radiative cooling is incorporated in Equation (\ref{eq:en}) 
through the term $\Tilde{\Lambda} \equiv n_{e}n_{H}\Lambda(T)$ using a tabulated time-dependent 
isobaric non-equilibrium (NEQ) cooling function \citep{SD93, Sutherland+18, DM2016} at solar metallicity, 
spanning the temperature range $10^{4}\K \leq T \leq 10^{9}\K$ (Figure \ref{fig:NEQcool}).}
While ionization equilibrium provides a good approximation for $T\gtrsim10^{6}\K$, 
the rapidly evolving thermal history of SN-heated gas at lower temperatures can 
lead to significant departures from equilibrium. A time-dependent NEQ cooling 
prescription may therefore provide a more realistic description of the thermal 
evolution of the SN-driven ISM than an equilibrium cooling function. 

Photoelectric heating from dust grains, which can be an important heating mechanism in the cold neutral medium, is not included in the energy equation. This process primarily affects gas with temperatures below $10^{4}\K$, where neutral atomic species become abundant \citep{Wolfire+95, JM06}. Although a small fraction of the simulated volume may reach temperatures below $10^{4}\K$, our analysis focuses on the warm and hot phases of the ISM ($T\geq10^{4},\K$), where radiative cooling and SN energy injection dominate the thermal evolution. This treatment enables us to consistently capture the transition from 
the adiabatic Sedov--Taylor (ST) phase to the radiative phase of SN remnants, 
allowing a realistic description of shock compression, thermal instability, and multiphase 
structure formation in a magnetized ISM.

In a majority of our simulations, we evolve the ideal MHD Equations (\ref{eq:ce})--(\ref{eq:en}) on a uniform, non-rotating, non-stratified, 
three-dimensional Cartesian grid of volume $(256\pc)^{3}$, having a spatial 
resolution of $\Delta x = \Delta y = \Delta z = 1\pc$, and periodic boundary conditions in all directions. In addition, we perform two higher-resolution simulations, one using the ideal MHD equations and the other including non-ideal MHD effects, in the same computational volume of $(256\pc)^{3}$, but having spatial resolution of $\Delta x = \Delta y = \Delta z = 0.64\pc$, 
corresponding to a grid of $400^{3}$ cells. In all runs, the gas is initially uniform, with its initial density $n_{0}$ set by the 
gas surface density $\Sigma_{\rm g}$ and SN surface rate density $\dot{\Sigma}_{\rm SN}$ 
(see Section \ref{sec:setups}). Further, the initial velocity is set to zero, initial temperature to $10^{4}\K$ while the initial magnetic field is chosen to 
be uniform $\BB = B_{0}(1,0,0)$, with $B_0\approx$ (2.37--5.07)$\nG$, corresponding to an initial plasma beta of $\beta_{\rm in}=10^7$. In order to compute the fluxes, we use the five-wave HLLD Riemann solver \citep{MK05} together with the constrained transport (CT) scheme, with UCT\_HLLD \citep{Mignone:2020qec} averaging of electric field $\EE$ at the zone edges, to maintain the divergence-free nature of magnetic fields ($\nabla\cdot\BB =0$). Using 
the staggered magnetic fields, we find that the volume-averaged value of the dimensionless 
divergence error, defined as $\epsilon_{\nabla\cdot B} = |\nabla\cdot{\bf B}|\,\Delta/|{\bf B}|$
($\Delta$ is the grid resolution), remains consistently of order $10^{-12}$--$10^{-13}$ across all 
the runs. The maximum value is $O(10^{-9})$, but the fraction of cells having these values 
are less than $10^{-7}$. Time integration is performed using a third-order Runge--Kutta (RK3) scheme with a Courant--Friedrichs--Lewy (CFL) number of $0.3$. 

\subsection{Supernovae Injection}
\label{sec:SN_inj}

We model SN driving by selecting explosion sites randomly throughout the computational 
domain. For each event, we draw three random numbers from a uniform distribution 
over the grid, and the corresponding cell is assigned as the explosion center. A total 
thermal energy of $E_{\rm inj}=10^{51}\,\erg$ and ejecta mass of $M_{\rm inj}=3\,M_\odot$ 
are deposited within a spherical region of radius $r_{\rm inj} = 4\Delta$, where $\Delta=1\,\pc$ 
is the grid resolution. The choice of injection radius `$r_{\rm inj}$' is critical in numerical 
implementation of SN feedback (e.g., \citep{KO15a, Gatto+15, Gent+20}). This is because 
if the deposited energy is distributed over an excessively large volume, the remnant can 
bypass the adiabatic ST phase and enter the radiative regime prematurely 
due to excessive numerical cooling. Conversely, an excessively small injection region 
requires the code to resolve the earliest stages of the blast wave with unnecessarily small 
time steps, substantially increasing the computational cost. We therefore adopt 
$r_{\rm inj} = 4\pc$, which remains well below the shell-formation (cooling) radius in all 
our simulations. For the fiducial densities considered here, $R_{\rm sf}\simeq35.5\pc$ 
for $n_0=1\cmn$ and $R_{\rm sf}\simeq19\pc$ for $n_0=4.55\cmn$, ensuring that the 
cooling radius is resolved by approximately 9 and 5 times the $r_{\rm inj}$, respectively. Here, $R_{\rm sf}$ is the shell radius at the time of shell formation. This allows 
the ST phase, shell formation, and the associated momentum injection into the ISM to 
be captured reliably. As a validation of our implementation, we present in Appendix \ref{appen:sn_evolve}, the evolution of an isolated SN remnant expanding into both uniform 
non-magnetized and strongly magnetized media. The simulations reproduce the 
theoretically expected shell-formation time, radial evolution, and remnant morphology, 
in good agreement with classical analytic models and previous numerical studies 
\citep{Cioffi+88, Blondin+98, KO15a}.

\subsection{Simulation Runs}
\label{sec:setups}

Our simulations can be thought of as representing local patches of the ISM embedded 
within a galactic disk. We first formulate the SN-driven turbulence relations in terms of local volumetric quantities, namely the volumetric ambient density $n_{0}$ and the 
volumetric SN rate $\dot{n}_{\rm SN}$. To connect these quantities with galactic-scale 
parameters, we adopt a stratified disk model in which the gas is in vertical hydrostatic 
equilibrium. Assuming that the spatial distribution of SN progenitors approximately follows 
the gas distribution, we then relate these volumetric quantities to the gas surface density 
$\Sigma_{\rm g}$ and the SN surface rate density $\dot{\Sigma}_{\rm SN}$, 
yielding
\EQ
n_0 \approx \,1.1\times10^{-3}\,\cmcube\,E_{51}^{-1.94}\left(\frac{\Sigma_{\rm g}}{\msol\pc^{-2}}\right)^{5.16} \, \left(f_{\rm SN}\frac{\dot{\Sigma}_{\rm SN}}{\Myr^{-1}\kpc^{-2}}\right)^{-1.56},
\label{n_strat_main}
\EN
and
\EQ
\dot n_{\rm SN}\approx\,1.6\times 10^{-2}\Myr^{-1}\kpc^{-3}E_{51}^{-1.94}\left(\frac{\Sigma_{\rm g}}{\msol\pc^{-2}}\right)^{4.16} \, \left(f_{\rm SN}\frac{\dot{\Sigma}_{\rm SN}}{\Myr^{-1}\kpc^{-2}}\right)^{-0.56}.
\label{nsn_strat_main}
\EN

The derivation of these scaling relations and the assumptions involved in converting surface quantities to local volumetric quantities are discussed in Appendix \ref{appen:scaling_relations}.

We consider five ideal MHD runs SN1--SN5 at $256^{3}$ resolution, together with two higher-resolution simulations at $400^{3}$. The latter comprise one ideal (SN2\_HR) and one non-ideal run (SN2\_NID) with explicit viscosity and magnetic resistivity. The simulation parameters are summarised in Table \ref{tab:setups}. The first six columns specify the adopted physical parameters and initial conditions for each run, while the final two columns lists the total number of SNe injected by the end of each run and the corresponding evolution time. The values of $n_{0}$ and $\dot{n}_{\rm SN}$ are obtained using \Eqs{n_strat_main}{nsn_strat_main}, assuming $f_{\rm SN}=1$ and $\zeta=0$. Runs SN1--SN4 are chosen such that the initial $n_0=1\cmcube$, allowing us to investigate the effect of increasing the SN rate. In contrast, SN5 adopts a higher ambient density, $n_0=4.55\cmcube$, together with a {high} SN rate 
to represent a denser, more vigorously driven ISM. The volumetric SN rate is 
kept constant throughout each simulation, which in turn determines the time interval $dt_{\rm SN} = (\dot{n}_{\rm SN}V_{\rm box})^{-1}$ between successive SNe events. 

\begin{table}[H]
\caption{Summary of the simulation parameters. The columns list the gas surface
density ($\Sigma_{\rm g}$), surface SN rate ($\dot{\Sigma}_{\rm SN}$), ambient
number density ($n_{0}$), volumetric SN rate ($\dot{n}_{\rm SN}$), the corresponding mean interval between successive SNe ($dt_{\rm SN}$), initial 
magnetic field strength ($B_{0}$), total number of SNe injected and the duration 
over which the simulations were evolved ($t_{\rm evol}$). Units are:
$\Sigma_{\rm g}$ ($\msol\,\pc^{-2}$), $\dot{\Sigma}_{\rm SN}$ ($\Myr^{-1}\,\kpc^{-2}$),
$n_{0}$ ($\cmcube$), $\dot{n}_{\rm SN}$ ($\Myr^{-1}\,\kpc^{-3}$),
$dt_{\rm SN}$ (Myr), $B_{0}$ ($\nG$), \# of SN, and $t_{\rm evol}$ (Gyr).
}
\label{tab:setups}
\begin{tabularx}{\textwidth}{lcccccccc}
\toprule
\textbf{Run} & \boldmath{$\Sigma_{\rm g}$} & \boldmath{$\dot{\Sigma}_{\rm SN}$} & \boldmath{$n_{0}$} &
\boldmath{$\dot{n}_{\rm SN}$} & \boldmath{$dt_{\rm SN}$} & \boldmath{$B_{0}$} & \textbf{\# of SN} & \boldmath{$t_{\rm evol}$} \\
\midrule
SN1 &  5.65 &      4 & 1.00 &   10 & 5.94 & 2.37 & 169 & $1.0$ \\
SN2 & 11.32 &     39 & 1.00 &   50 & 1.19 & 2.37 & 840 & $1.0$ \\
SN3 & 27.88 &    766 & 1.00 &  400 & 0.15 & 2.37 & 5503 & $0.8$ \\
SN4 & 63.30 & 11,532 & 1.00 & 2650 & $2.2\times10^{-2}$ & 2.37 & 18,083 & $0.41$ \\
SN5 & 50.00 &  2000 & 4.55 & 2650 & $2.2\times10^{-2}$ & 5.05 & 18,313 & $0.41$\\
SN2\_HR & 11.32 &     39 & 1.00 &   50 & 1.19 & 2.37 & 506 & $0.60$ \\ 
SN2\_NID & 11.32 &     39 & 1.00 &   50 & 1.19 & 1.36 & 209 & $0.25$ \\
\bottomrule
\end{tabularx}
\end{table}

The SN2 run serves as our fiducial run throughout this work, with 
$n_{0}=1\cmcube$ and $\dot{n}_{\rm SN}=50\Myr^{-1}\kpc^{-3}$. These values are 
broadly consistent with those commonly adopted for studies of the diffuse ISM \citep{Hill+12,Gent+23}. 
Runs SN1 and SN3 retain the same initial density as SN2 but we adopt SN rates of 
$0.2\,\dot{n}_{\rm SN,2}$ and $8\,\dot{n}_{\rm SN,2}$, respectively. As mentioned 
above, together with SN4, these simulations form a sequence in which $n_{0}$ is 
kept fixed while the SN driving strength is systematically increased, enabling us to isolate the effects of increasingly vigorous stellar feedback. The SN5 run probes a denser ISM environment with $n_{0} = 4.55\cmcube$ and enhanced SN driving, corresponding to conditions expected in strongly star-forming regions.

Although the SN rates adopted in SN4 and SN5 exceed those typically 
inferred for present-day spiral galaxies, these simulations nevertheless serve as 
useful experiments for probing the response of the ISM to extreme levels of SN 
activity. Rather than representing a specific galactic environment, they allow us to explore the transition from a genuinely multiphase medium to a regime dominated by a nearly volume-filling hot phase. Such conditions may arise transiently in intense star-forming regions, or rapidly evolving galaxies, undergoing episodes of enhanced star formation. The primary goal of these runs is therefore not to model any particular system in detail, but to investigate how the statistical properties of turbulence, magnetic-field amplification, and ISM phase structure change as the energy injection rate is progressively increased. 

\section{Results from Ideal MHD Simulations}
\label{sec:results_id}
\unskip

\subsection{Time Evolution of Kinetic and Magnetic Energy Densities}
\label{sec:eden_evol}

\begin{figure}[ht!]

\includegraphics[width=0.99\textwidth]{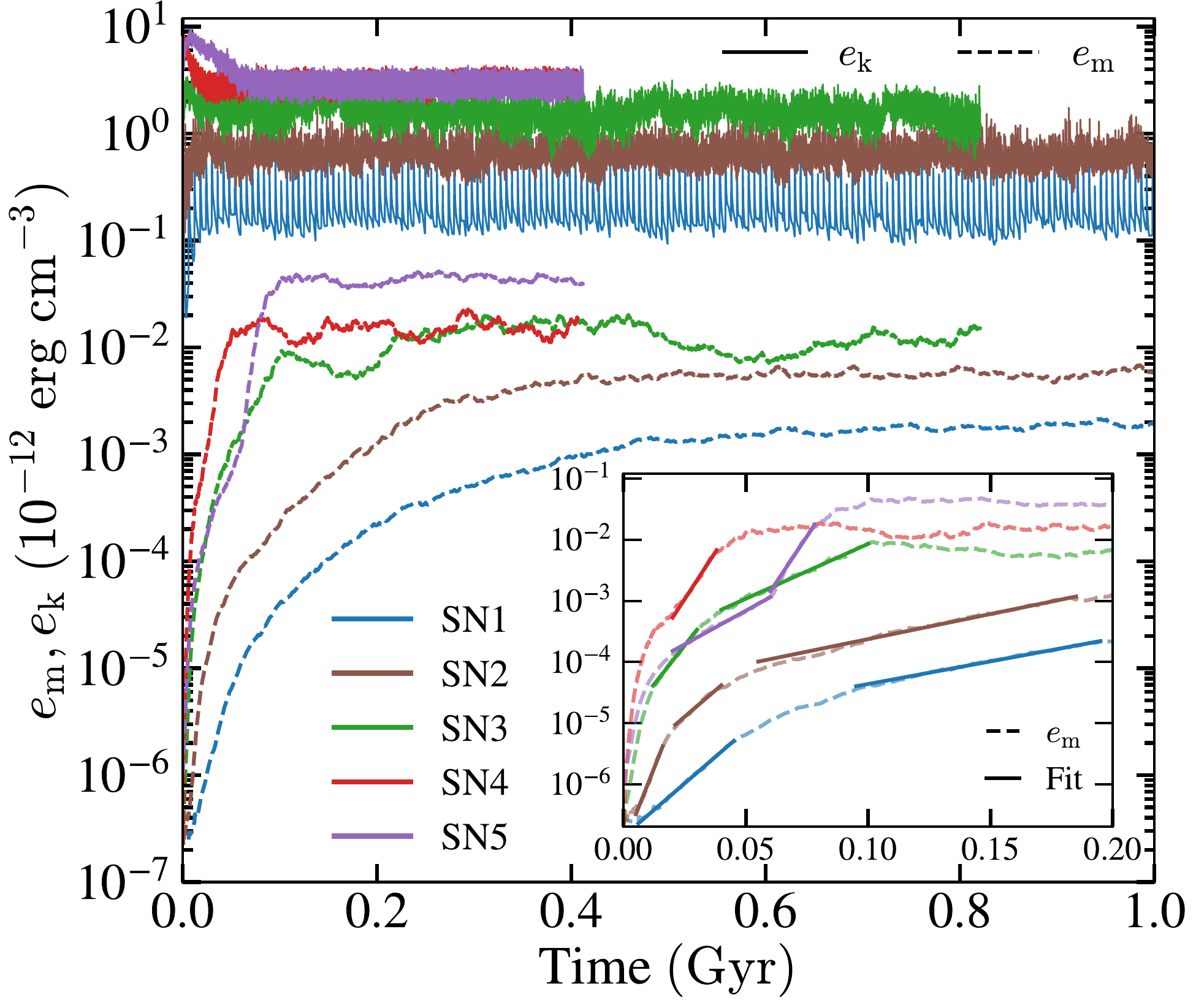}  
\caption{Time evolution of the volume-averaged kinetic ($e_{\rm k}$, solid lines) and magnetic ($e_{\rm m}$, dashed lines) energy densities for all five simulation runs (SN1--SN5), spanning upto $1\Gyr$ of evolution. In all runs, $e_{\rm k}$ rapidly attains a quasi-stationary turbulent state within $\lesssim0.05\Gyr$ of the onset of SN driving, with higher SN rates sustaining larger saturated values. In runs SN1 and SN2, the evolution of $e_{\rm m}$ shows a clearly identifiable early phase of exponential amplification, followed by slower growth before eventually reaching saturation. Runs SN3--SN5 exhibit more complex amplification histories, including a phase of rapid growth during the early evolution. 
{The inset expands the first $0.2\Gyr$ to highlight these early amplification phases.} Run SN5, with an initial ambient density and SN rate $4.55$ and $\sim50$ times those of SN2, respectively, achieves the highest saturated $e_{\rm m}$ among all runs.
}
\label{fig:energy_avg}
\end{figure}

Figure \ref{fig:energy_avg} shows the time evolution of the volume-averaged kinetic ($e_{\rm k}$, solid lines) and magnetic ($e_{\rm m}$, dashed lines) energy densities across all simulation runs. The kinetic energy responds almost immediately to the SNe driving. Within a brief transient period of less than $0.05\Gyr$, $e_{\rm k}$ rises from zero and settles into a quasi-stationary turbulent state, fluctuating thereafter around a characteristic mean value. The periodic spikes visible in $e_{\rm k}$ throughout the evolution are a direct imprint of individual SN explosions, each injecting a burst of thermal energy which in turn drives motions in the surrounding medium. For runs SN1--SN3, the saturated $e_{\rm k}$ increases with SN rate, reflecting the larger mechanical power injected into the ISM. At the highest driving rate, however, runs SN4 and SN5 attain nearly identical saturated kinetic energy densities, consistent with their identical volumetric SN rates. 

The evolution of $e_{\rm m}$ is considerably richer, with the different stages of amplification being most clearly identifiable in SN1 and SN2. In both runs, the early exponential-growth phase extends to $\sim0.2\Gyr$, but is not characterised by a single growth rate. The inset in Figure \ref{fig:energy_avg} expands this phase of the evolution, allowing the different exponential-growth intervals to be distinguished more clearly. For SN1, fitting 
$e_{\rm m}\propto\exp(\gamma t)$ we obtain $\gamma=80.0\pm0.18\Gyr^{-1}$ over 
$6$--$45\Myr$ and $17.05\pm0.04\Gyr^{-1}$ over $95$--$195\Myr$. The corresponding growth rates for SN2 are $233.3\pm1.36\Gyr^{-1}$ over $5$--$16\Myr$, $79.16\pm0.50\Gyr^{-1}$ over $21$--$40\Myr$, and $18.88\pm0.04\Gyr^{-1}$ over $55$--$185\Myr$. This is followed by a slower, approximately linear growth of $e_{\rm m}$ until $\sim0.4$--$0.45\Gyr$, after which the magnetic energy approaches saturation. The quoted uncertainties represent the statistical uncertainties of the exponential fits over the specified intervals.

In contrast, the behaviour of SN3--SN5 is less readily separated into 
well-defined growth phases. These runs undergo a period of very rapid growth in $e_{\rm m}$ during approximately the first $0.01\Gyr = 10\Myr$ of their evolution, when the SN-driven turbulent medium is still developing. We therefore do not assign a characteristic growth rate to this initial transient phase. At later times, $e_{\rm m}$ in SN3 undergoes slower amplification with $\gamma=117.24\pm0.14\Gyr^{-1}$ over $12$--$30\Myr$ and
$41.33\pm0.04\Gyr^{-1}$ over $40$--$100\Myr$, while SN4 has
$\gamma=141.2\pm0.2\Gyr^{-1}$ over $20$--$40\Myr$. Run SN5 exhibits a more
complex evolution, with $\gamma=50.71\pm0.04\Gyr^{-1}$ over $20$--$60\Myr$,
followed by a period of more rapid amplification with
$\gamma=138.64\pm0.16\Gyr^{-1}$ over $60$--$78\Myr$.
Despite having identical volumetric SN rates, the aforementioned growth rates indicate that early amplification of $e_{\rm m}$ is slower in SN5 than in SN4. This can be attributed to the higher initial ambient density in SN5 
($n_{0} = 4.55\cmn$), where expanding SNe shells have to sweep up and accelerate a larger mass of gas, causing them to decelerate more rapidly and thereby driving lower turbulent velocities in the ambient medium. {Nevertheless}, SN5 ultimately reaches a higher saturated magnetic energy density than SN4. This could indicate that an initially denser ambient medium evolves 
toward a different turbulent multiphase state.

Thus, although the comparison between SN1 and SN2 indicates faster early amplification with increasing SN rate, the evolution of SN3--SN5 shows that the dependence on SN rate cannot be described by a single characteristic growth rate. 
This is in qualitative agreement with \citet{Gent+21}, who also reported erratic magnetic-field growth in SN-driven turbulence.

Table \ref{tab:avg_param} summarises the time-averaged turbulent and magnetic
properties of the ISM and their dependence on the SN rate and ambient density.
The averages are computed over the saturated phase of $e_{\rm m}$, spanning
$t=0.56$--$1.0\Gyr$ for SN1--SN2, $0.6$--$0.8\Gyr$ for SN3, and $0.2$--$0.41\Gyr$ 
for SN4--SN5. For runs SN1--SN4, which have the same initial ambient density but 
differ in SN rates, $\langle\vrms\rangle_{\rm sat}$ increases substantially, 
from $\sim$$6$ to $\sim$$200\kms$, as the SN rate increases. In contrast, the 
density-weighted rms velocity increases more moderately, from $\langle v^{\rho}_{\rm rms}\rangle_{\rm sat}\sim5$ to $\sim$$18\kms$.
The density-weighted rms sound speed also increases, particularly at the highest 
SN rates, reaching $\sim$$162\kms$ in SN4. Consequently, the density-weighted rms 
Mach number is $\mathcal{M}^{\rho}_{\rm rms}$$\sim$0.4--0.7, despite nearly two 
orders of magnitude variation in the SN rate. Thus, the increase in turbulent 
velocities with stronger SN driving is accompanied by increasingly hotter gas and 
correspondingly larger sound speeds.
This trend is also reflected in the rapid growth of the hot gas volume filling fraction ($f_{V}^{\rm h} = V_{\rm hot}/V_{\rm tot}, T > 10^{5.5}\K$), which increases from only $\sim$2--10\% in SN1--SN2, $\sim70\%$ in SN3, to near-unity in SN4 (see Section \ref{sec:vol_mass_fracs}). The ISM therefore progressively transitions towards a hot, volume-filling medium as the SN rate increases. At the same time, $\langle\brms\rangle_{\rm sat}$ steadily increases from $\sim0.2\,\upmu\rm G$ in SN1 to $\sim0.6\,\upmu\rm G$ in SN4, indicating more efficient amplification of magnetic fields in the more vigorously driven runs. Interestingly, the ratio $e_{\rm m}/e_{\rm k}$ remains at the level of $\sim$0.5--1\%, and even decreases slightly from SN1 to SN4, implying that although stronger driving amplifies the magnetic field, the kinetic energy grows even more rapidly.

In contrast, SN5, which combines both a very high SN rate and an initial ambient density approximately five times larger than the fiducial runs, exhibits a qualitatively different behaviour. Despite its large $\langle\vrms\rangle_{\rm sat} \sim 259\kms$, 
$\langle v^{\rho}_{\rm rms}\rangle_{\rm sat} \sim 8\kms$, while the density-weighted rms sound speed is $\sim 73\kms$. This is consistent with its comparatively low
$\langle\mathcal{M}^{\rho}_{\rm rms}\rangle_{\rm sat} \sim 0.33$. Nevertheless, SN5 produces the strongest magnetic field, $\langle B_{\rm rms}\rangle_{\rm sat}\approx1\,\upmu{\rm G}$, and attains the highest saturated $\langle e_{\rm m}/e_{\rm k}\rangle_{\rm sat}$ value among all the runs. While its high SN rate provides vigorous turbulent driving, the higher saturation level of  $\langle e_{\rm m}/e_{\rm k}\rangle$, compared to SN4 (which has the same volumetric SN rate), may partly reflect the higher initial ambient density. Although SN5 develops a nearly volume-filling hot phase ($\sim97\%$), dense structures continue to persist within this hot background. The comparatively 
low value of $\langle\mathcal{M}^{\rho}_{\rm rms}\rangle_{\rm sat} \sim 0.33$ therefore reflects the global thermodynamic state of the gas sampled by the density-weighted quantities, while the large difference between $\langle v_{\rm rms}\rangle_{\rm sat}$ and $\langle v^{\rho}_{\rm rms}\rangle_{\rm sat}$ highlights the importance of density weighting when characterising its turbulent motions.

\begin{table}[H]

\caption{Time-averaged physical quantities during the saturated phase of the magnetic energy evolution. For each run, the averages are evaluated over the corresponding saturated time interval in the time-series data. The quoted $1\sigma$ values represent the temporal standard deviation about the mean over the same interval and therefore quantify the temporal variability. 
\label{tab:avg_param}}
\begin{tabularx}{\textwidth}{LCCC}
\toprule
\textbf{Run} &
\boldmath{$\langle v_{\rm rms}\rangle_{\rm sat}$} &
\boldmath{$\langle B_{\rm rms}\rangle_{\rm sat}$} &
\boldmath{$\left\langle e_{\rm m}/e_{\rm k}\right\rangle_{\rm sat}$} \\
&
\boldmath{$(\kms)$} &
\boldmath{$(\upmu{\rm G})$} &
\\
\midrule
SN1 & $6.4 \pm 7.3$  & $0.21 \pm 0.01$ & $(1.1 \pm 0.4)\times10^{-2}$ \\
SN2 & $34 \pm 30$    & $0.37 \pm 0.01$ & $(9.2 \pm 2.8)\times10^{-3}$ \\
SN3 & $120 \pm 26$   & $0.52 \pm 0.05$ & $(8.2 \pm 2.8)\times10^{-3}$ \\
SN4 & $200 \pm 25$   & $0.61 \pm 0.05$ & $(5.5 \pm 1.2)\times10^{-3}$ \\
SN5 & $259 \pm 17$   & $1.04 \pm 0.03$ & $(1.65 \pm 0.20)\times10^{-2}$ \\
\midrule
\textbf{Run} &
\boldmath{$\langle\mathcal{M}^{\rho}_{\rm rms}\rangle_{\rm sat}$} &
\boldmath{$\langle v^{\rho}_{\rm rms}\rangle_{\rm sat}$} &
\boldmath{$\langle c^{\rho}_{s,{\rm rms}}\rangle_{\rm sat}$} \\
&
&
\boldmath{$(\kms)$} &
\boldmath{$(\kms)$} \\
\midrule
SN1 & $0.41 \pm 0.06$ & $4.9 \pm 1.4$  & $11.3 \pm 0.8$ \\
SN2 & $0.67 \pm 0.06$ & $9.0 \pm 1.4$  & $13.0 \pm 1.3$ \\
SN3 & $0.62 \pm 0.09$ & $13.0 \pm 1.5$ & $26.0 \pm 2.6$ \\
SN4 & $0.59 \pm 0.34$ & $17.6 \pm 1.0$ & $162.0 \pm 6.0$ \\
SN5 & $0.33 \pm 0.28$ & $8.3 \pm 0.5$  & $73.0 \pm 0.6$ \\
\bottomrule
\end{tabularx}

\end{table}

\subsection{3D Volume Rendering}
\label{sec:3d_plot}

\begin{figure}[H]
    
    \includegraphics[width=\textwidth]{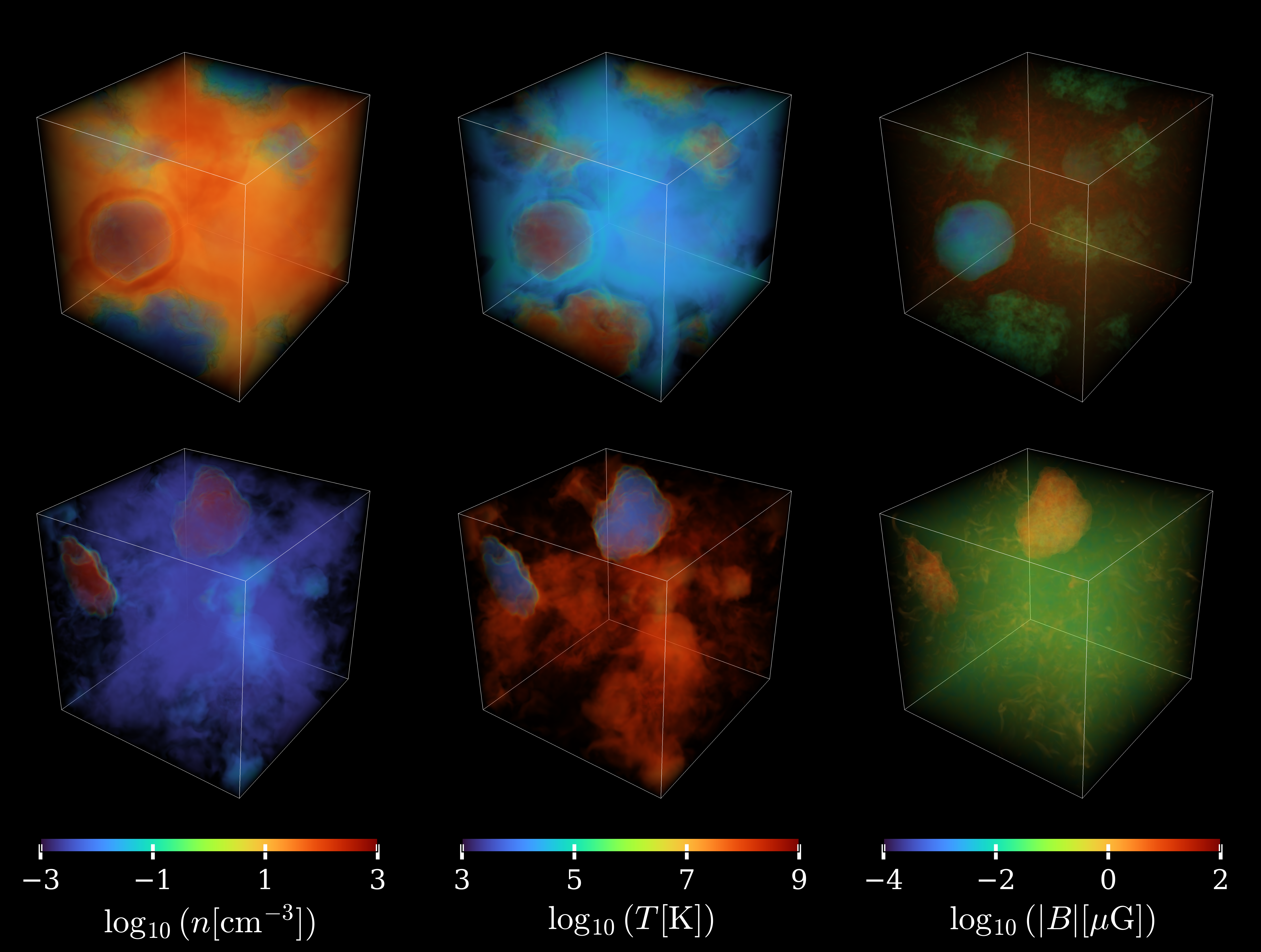}
    \caption{3D volume renderings for runs SN2 (top row) and SN5 (bottom row). From left to right, the columns show the spatial distribution of $\log(n [\cmcube])$, $\log(T [\K])$ and $\log(B [\G])$. The size of the domain is $(256\pc)^{3}$.}
    \label{fig:3d_plots}
\end{figure}

In Figure \ref{fig:3d_plots}, we show the 3D volume rendering of the simulation domain for two representative runs: SN2 (top row) and SN5 (bottom row). From left to right, the columns show the volume renderings of the logarithms of density (first column), temperature (second column), and magnetic field strength (third column). These renderings reveal a striking contrast in the morphological and thermodynamic structure of the ISM between runs SN2 and SN5. For example, in SN2, the density field shows prominent individual SN remnant shells that are beginning to interact due to the moderate SN rate, producing a network of overlapping, yet still distinguishable, shock-compressed structures embedded in a diffuse background. The temperature distribution correspondingly exhibits localised hot bubbles associated with these remnants, with partial overlap but without forming a fully volume-filling hot phase. The magnetic field traces these structures, showing amplification along shock fronts and in compressed regions, while having a relatively smooth spatial distribution.

In contrast, SN5 (bottom row), with its substantially higher initial ambient density and SNe rate, displays a far more turbulent medium. The density distribution is inhomogeneous, with localised regions of strong compression, surrounded by low density, hot gas. The temperature distribution is dominated by a nearly volume-filling hot phase, consistent with the substantially higher SN rate. It also evident that localised pockets of cooler gas, spatially coincide with regions of enhanced density, suggestive of radiatively cooled, compressed SN remnant shells. The rendering of the magnetic field strength shows localised regions of enhanced field strength embedded within a nearly volume-filling background of relatively weaker magnetic fields. This behavior can be understood as a consequence of the increased SN driving, which injects energy at a much higher rate. This leads to more frequent interactions between expanding SN remnants and repeated compression of the gas. The higher ambient density may further promote rapid radiative cooling in compressed regions, potentially contributing to the formation of localised dense, relatively cool structures within the predominantly hot medium.

\subsection{Volume and Mass Filling Fractions}
\label{sec:vol_mass_fracs}

Random SN heating, coupled with radiative cooling, naturally establishes a multiphase ISM in our simulations. We classify the gas into three temperature-defined phases: a cold phase ($T < 10^{3.99}\K$), a warm phase ($10^{3.99} \leq T \leq 10^{5.5}\K$), and a hot phase ($T > 10^{5.5}\K$)\endnote{Note that even though we set a temperature floor at $10^{4}\K$, the temperature does not cutoff abruptly, but rather decreases smoothly. The value of $\Lambda$ in Equation (\ref{eq:en}) is multiplied by $1-\operatorname{sech}((T/T_{\rm cut})^{12})$ with $T_{\rm cut} = 10^{4}\K$, to get a smooth cut-off for the cooling curve.}. 
As seen in Figure \ref{fig:3d_plots}, the minimum temperatures attained in our simulations are of the order of a few thousand Kelvin, typically $\sim$$5000\K$. Thus, the cold phase defined here does not correspond to the classical cold neutral medium (CNM), which requires temperatures of order $10^{2}\K$ or lower and additional physics. Rather, we adopt the classification into cold, warm, and hot phases to distinguish the different temperature regimes within our simulated ISM, with the cold phase representing the relatively cooler gas below the adopted cooling cutoff.
The volume and mass fractions discussed here are computed from 3D snapshots in 
the saturated phase of $e_{\rm m}$ evolution, separated by $\approx$$20\Myr$ for SN1--SN2 and $\approx$$10\Myr$ for SN3--SN5, and listed in Table \ref{tab:mass_vol_frac}. For each run, this comprises approximately $20$--$23$ snapshots over the corresponding time intervals specified earlier in Section \ref{sec:eden_evol}. Unless stated otherwise, we adopt the same temporal sampling for the statistical quantities, time-averaged power 
spectra etc., presented in the subsequent subsections.

A quick glance at Table \ref{tab:mass_vol_frac} shows a clear dependence of 
$\langle f_{V}\rangle$ on the supernova driving rate and ambient 
density. For runs SN1--SN4, which have the same initial ambient density, increasing the SN rate produces a clear transition from a cold- to a hot-volume-dominated medium. In particular, $\langle f_{V}^{\rm h}\rangle$ increases from $\sim$$2\%$ in SN1 and $\sim$$10\%$ in SN2 to $\sim$$70\%$ in SN3 and $\sim$$99\%$ in SN4, while $\langle f_{V}^{\rm c}\rangle$ decreases from $\sim$$97\%$ to less than $1\%$. This approach towards a nearly volume-filling hot phase at the highest SN rates is a consequence of our non-stratified, periodic box setup, in which 
hot gas cannot escape vertically from the computational domain.

\begin{table}[H]

\caption{Average values of volume $\langle f_{\rm V}\rangle$ and mass $\langle f_{\rm M}\rangle$ 
fractions of the cold, warm, and hot phases for runs SN1--5. These are obtained by averaging over 
several snapshots selected from the saturated phase of the magnetic-energy evolution of each run, 
with the quoted uncertainties representing the temporal variation among the selected snapshots.}
\label{tab:mass_vol_frac}
\begin{tabularx}{\textwidth}{lCCC}
\toprule
\textbf{Run} & \boldmath{$\langle f_{V}^{\rm c}\rangle$} & \boldmath{$\langle f_{V}^{\rm w}\rangle$} & \boldmath{$\langle f_{V}^{\rm h}\rangle$} \\
\midrule
SN1      & $0.97\pm0.01$ & $(1.0\pm0.3)\times10^{-2}$ & $0.02\pm0.010$ \\
SN2      & $0.83\pm0.09$ & $(6.8\pm2.0)\times10^{-2}$ & $0.10\pm0.08$ \\
SN3      & $0.22\pm0.03$ & $(7.2\pm2.0)\times10^{-2}$ & $0.70\pm0.05$ \\
SN4      & $(6.0\pm0.6)\times10^{-3}$ & $(1.5\pm0.2)\times10^{-3}$ & $0.99\pm0.0008$ \\
SN5      & $(2.8\pm0.05)\times10^{-2}$ & $(1.7\pm0.04)\times10^{-3}$ & $0.97\pm0.0005$ \\
\midrule
\textbf{Run} & \boldmath{$\langle f_{M}^{\rm c}\rangle$} & \boldmath{$\langle f_{M}^{\rm w}\rangle$} & \boldmath{$\langle f_{M}^{\rm h}\rangle$} \\ 
\midrule
SN1      & $0.998\pm0.004$ & $(2.0\pm4.0)\times10^{-3}$ & $(4.0\pm5.0)\times10^{-5}$ \\
SN2      & $0.988\pm0.007$ & $(1.1\pm0.7)\times10^{-2}$ & $(7.0\pm7.0)\times10^{-4}$ \\
SN3      & $0.936\pm0.006$ & $(5.0\pm0.6)\times10^{-2}$ & $(9.3\pm0.9)\times10^{-3}$ \\
SN4      & $0.960\pm0.003$ & $(2.9\pm0.2)\times10^{-2}$ & $(8.5\pm1.6)\times10^{-3}$ \\
SN5      & $0.990\pm0.0002$ & $(7.0\pm0.2)\times10^{-3}$ & $(1.3\pm0.06)\times10^{-3}$ \\
\bottomrule
\end{tabularx} 
\end{table}

The mass distribution, however, remains strongly dominated by the temperature-defined cold phase. It contains $\sim$$99.8\%$, $98.8\%$, $93.6\%$, and $96.0\%$ of the total mass in SN1--SN4, respectively. Even in SN3 and SN4, where the hot phase occupies most of the volume, it contains less than $1\%$ of the total mass. Thus, increasing the SN rate strongly redistributes the volume towards hot, low-density gas without producing a corresponding redistribution of the mass.

Run SN5, which has the same volumetric SN rate as SN4 but an initial ambient density $\sim$$4.55$ times larger, is similarly dominated by hot gas in volume ($\sim$$97\%$), while $\sim$$99\%$ of its mass remains in the temperature-defined cold phase. Its cold-phase volume fraction ($\sim$$2.8\%$) is larger than in SN4 ($\sim$$0.6\%$), indicating that a larger fraction of dense, low-temperature gas persists at the higher ambient density despite the similarly large hot-gas filling fraction. Overall, the simulations show that the volume distribution of the different temperature phases is highly sensitive to the SN driving rate and ambient density, whereas the mass remains overwhelmingly concentrated in the low-temperature gas.

\subsection{Probability Distribution Functions of Density} 
\label{sec:pdfs_den}

\begin{figure}[H]

\includegraphics[width=\textwidth]{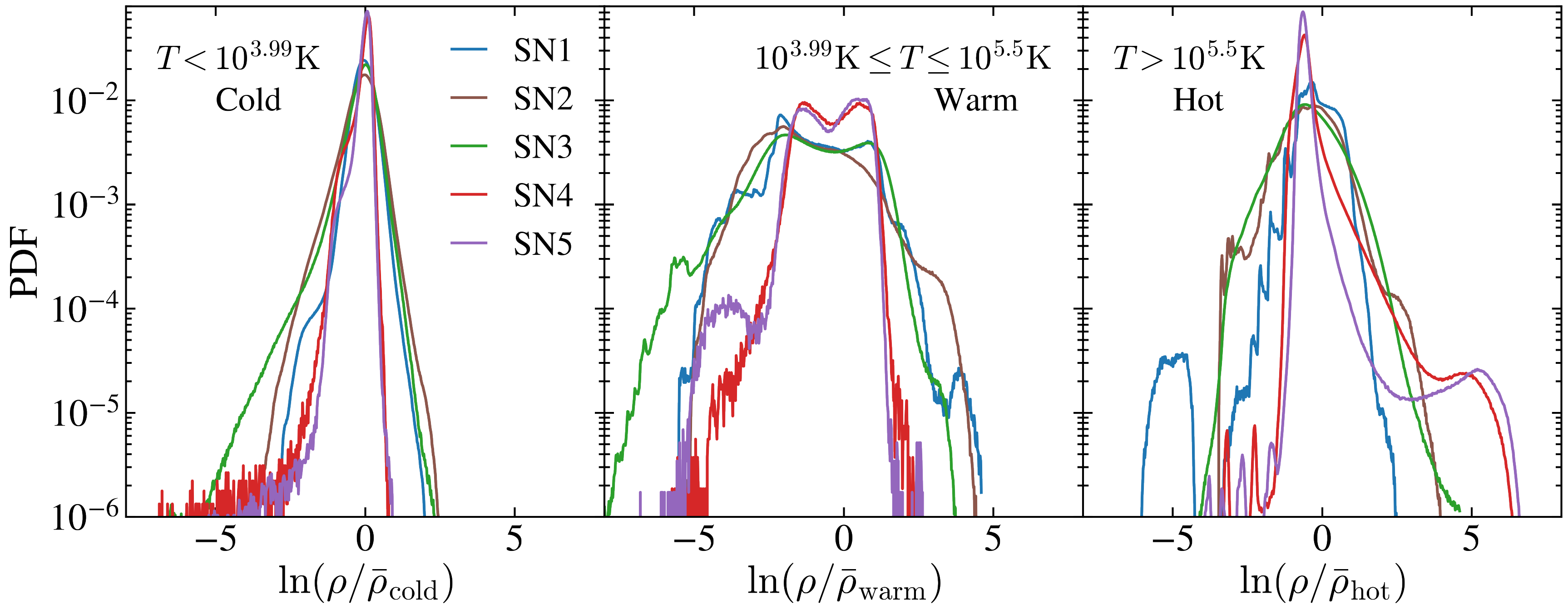}
\caption{Probability distribution functions (PDFs) of the logarithmic normalized density, 
$\ln(\rho/\mrho)$, for the cold ($T < 10^{3.99}\K$, (\textbf{left})), warm 
($10^{3.99} \K \leq T \leq 10^{5.5}\K$, (\textbf{middle})), and hot ($T > 10^{5.5}\K$, (\textbf{right})) phases 
of the ISM, measured from five simulation runs (SN1--SN5, shown in different colors). 
The cold phase exhibits a narrow distribution peaked close to $\mrho_{\rm cold}$, 
while the warm phase shows a broad, relatively flat distribution indicative of large 
density fluctuations driven by SN feedback. The hot phase displays wide, 
irregular distributions with significant run-to-run variation, reflecting the highly 
intermittent and inhomogeneous nature of the hot gas. Each density is normalized 
by the mean density of the respective phase, $\mrho$.}
\label{fig:pdfs_lnrho}
\end{figure}

In Figure \ref{fig:pdfs_lnrho}, we present the PDFs of the logarithmic normalized density, 
$\ln(\rho/\mrho_{\mathrm{phase}})$ for each phase across all five simulation runs. These 
PDFs are constructed by averaging over $\sim$$20$--$23$ 3D snapshots sampled in the 
statistically steady state of magnetic energy evolution.

In the cold phase (left panel), the PDFs across all runs are relatively narrow, with peaks located at negative values of $\ln(\rho/\mrho_\mathrm{cold})$. This is expected because the mean density, $\mrho_{\rm cold}$, is dominated by the presence of localised high-density structures that occupy only a small fraction of the cold-gas volume. Consequently, when the density is normalized by $\mrho_{\rm cold}$, the bulk of the volume-weighted distribution falls 
below the mean, shifting the peak to negative log-densities. This behaviour is consistent with a highly intermittent cold phase in which dense structures contribute disproportionately to the mass but not to the volume, a feature commonly seen in turbulent multiphase ISM simulations 
(e.g., \citep{VS94, AH05, HA07}). The remarkable similarity of cold-phase PDFs across all runs spanning SN rates from $1/5$ (in SN1) to $\sim$$50$ (in SN5) times that of SN2 further indicates that the internal density structure of cold gas may be regulated primarily by thermal instability and compressible turbulence rather than by the global SN rate. 

The most striking feature in the warm phase (middle panel) is the double-peaked structure visible in runs SN1 and SN2 at low SN rates, and perhaps more surprisingly also in runs SN4 and SN5 at the highest SN rates. The intermediate-rate run SN3 instead exhibits a broad distribution. The double-peaked morphology at low SN rates (SN1, SN2) can be understood in terms of thermal instability \citep{Field65, MO77}. Here, SN-driven pressure fluctuations displace the gas across thermally unstable regions of the cooling curve, producing distinct density populations within the warm phase. The coexistence of a 
lower-density diffuse warm component and a higher-density WNM-like component may 
therefore contribute to the observed bimodality. Similar bi-modal density structures has also been reported in previous numerical studies 
of the multiphase ISM at moderate SN rates (e.g., \citep{AB05, JM06, Hill+12, Gatto+15}). We note that such bimodal density distributions have also been reported in simulations of a thermally bistable, two-phase ISM driven by externally imposed turbulence, without explicit SN feedback \citep{SF22}.
The occurrence of a double-peaked structure in SN4 and SN5, despite their  
{much higher SN rates,} points to a qualitatively different physical origin for the bimodality in those runs. At such high energy injection rates, the bimodality probably indicates the presence of distinct warm-gas populations that have experienced different dynamical and thermal histories under intense SN driving. However, their precise physical origin cannot be established from the density PDFs alone and will require a more detailed analysis of the thermal and dynamical structure of the gas. 

In the hot phase (right panel), the density PDFs exhibit a systematic evolution
with increasing SN rate. Runs SN1 and SN2 show irregular and comparatively noisy
distributions that are shifted toward higher normalized densities, reflecting the
relatively small $f_{V}$ occupied by hot gas. At these low SN rates, the hot gas is therefore likely associated with relatively isolated or weakly overlapping SN-heated regions rather than a volume-filling hot medium. Run SN3 exhibits a smoother and more extended hot-phase PDF, indicating that the increased SN driving begins to sustain a pervasive hot component. Runs SN4 and SN5 show the most well-defined hot-phase PDFs, with pronounced peaks near $\ln(\rho/\bar{\rho}_{\rm hot})\approx0$. This is consistent with a hot phase occupying nearly the entire simulation volume, with 
$\langle f^{\rm h}_{V}\rangle\simeq0.99$ and $0.97$, respectively.

This progression closely follows the classical picture in which increasing SN activity leads to greater overlap of hot SN remnants and the establishment of a volume-filling hot ISM \citep{MO77, Cox05} as also found in previous numerical studies that report a similar transition as a function of SN rate or gas surface density \citep{AB05, Hill+12, KO15a, Gatto+15}. Comparing SN4 and SN5, which have identical volumetric SN rates but different initial ambient densities ($n_0 = 1$ versus $4.55\,\mathrm{cm}^{-3}$), SN5 exhibits a narrower and more prominent hot-phase peak. This indicates that the statistical properties of the hot gas remain sensitive to the ambient conditions and grow from a marginal, poorly filled component at low rates to a dominant, volume-filling 
medium at the highest driving rates explored here.

\subsection{PDFs of the Velocity and Magnetic Fields}
\label{sec:pdfs_velmag}

\begin{figure}[H]

\includegraphics[width=\textwidth]{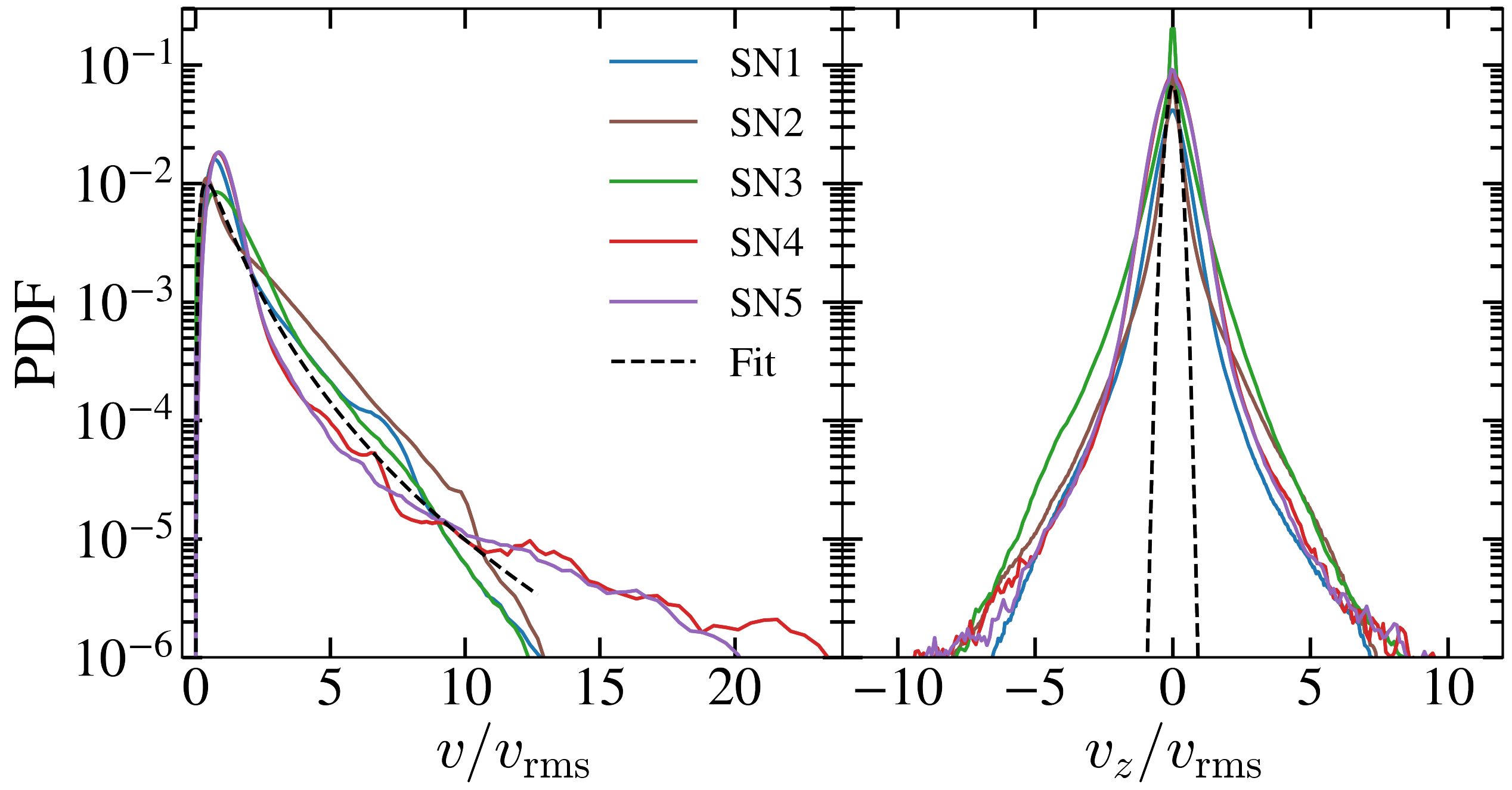}
\caption{PDFs of the velocity field for five simulation runs with varying SN 
rates, computed over the full simulation volume. The \textbf{left panel} shows the PDFs of the normalised total velocity, while the \textbf{right panel} shows the PDFs of $v_{z}/v_{\rm rms}$. The black dashed curve in the left panel shows a 
representative log-normal fit to the fiducial SN2 run, over $0.003\leq v/v_{\rm rms}\leq13$, with $\sigma=0.862\pm0.008$ and $R^2=0.98$, whereas that in the right panel represents a Gaussian fit over $-7.22\leq v_z/v_{\rm rms}\leq7.30$, with $\sigma=0.195\pm0.003$ and $R^2=0.953$. Here, $R^{2}$ is the co-efficient of determination. Each PDF is obtained by averaging over $\sim$20--23 snapshots in the saturated phase of magnetic field evolution.}
\label{fig:pdfs_vel}
\end{figure}

We now turn to the PDFs of the velocity and magnetic fields and examine their dependence on the SN rate. Figure \ref{fig:pdfs_vel} shows the PDFs of the normalized total velocity (left panel) and the normalized vertical component, $v_{z}/v_{\rm rms}$ (right panel), for five simulation runs, measured over the full simulation volume. 

The PDF of $v/v_{\rm rms}$ for SN2 is reasonably well described by a 
log-normal distribution (black dashed curve), while those of SN1 and SN3 exhibit broadly similar behaviour. As the SN rate increases, the distributions broaden, with SN4 and SN5 showing noticeable departures from log-normality, particularly in their extended high-velocity tails. These departures may reflect the coexistence of rapidly moving, shock-heated gas and relatively slower, denser regions, together with frequent interactions between expanding SN remnants under vigorous SN driving. On the other hand, the PDFs of 
$v_{z}/v_{\rm rms}$ exhibit clear non-Gaussian behaviour, with significant heavy tails relative to the Gaussian fit (black dashed curve), particularly in the more strongly driven runs. This is also evident from the values of the excess kurtosis $\kappa$ of the individual velocity components shown in Table \ref{tab:kurtosis_1}. Here, the moments $\mu_{1}, \mu_{2}$ 
and $\kappa$ are computed from the PDFs as,
\begin{align}
\text{Mean} \qquad
\mu_1 &=
\frac{\sum x\,P(x)}{\sum P(x)}
\\[4pt]
\text{Variance} \qquad
\mu_2 &=
\frac{\sum (x-\mu_1)^2 P(x)}{\sum P(x)}
\\[4pt]
\text{Excess Kurtosis} \qquad
\kappa &=
\frac{\sum (x-\mu_1)^4 P(x)}{\sum P(x)}
\,\mu_2^{-2} - 3,
\end{align}
where $P(x)$ is the PDF. Interestingly, Table \ref{tab:kurtosis_1} shows that runs SN1--SN3 exhibit large excess kurtosis values, $\kappa \approx$ 10--21, consistent with strongly intermittent velocity fluctuations associated with relatively isolated expanding SNe remnants and localised shock fronts. In contrast, $\kappa$ decreases to $\sim$$6$--$8$ in SN4 and SN5. This reduction likely reflects the transition to a nearly volume-filling hot medium at high SN rates, where frequent overlap of SN remnants produces a more continuously stirred turbulent background. Consequently, the velocity field becomes less dominated by rare isolated events and statistically smoother, even though the turbulence itself remains vigorous. Together, these results indicate that while 
the velocity magnitude retains a quasi log-normal character, individual velocity components show signatures of intermittency arising from SN-driven turbulence.

\begin{table}[H]

\caption{Time-averaged excess kurtosis ($\kappa$) of the normalised velocity 
and magnetic-field components in the saturated phase.
}
\label{tab:kurtosis_1}
\begin{tabularx}{\textwidth}{CCCCCCC}
\toprule
& \multicolumn{3}{c}{\boldmath{$\kappa(v_i/v_{\rm rms})$}}
& \multicolumn{3}{c}{\boldmath{$\kappa(B_i/B_{\rm rms})$}} \\
\cmidrule{2-7}
\textbf{Run} & \textbf{\emph{x}} & \textbf{\emph{y}} & \textbf{\emph{z}} & \textbf{\emph{x}} & \textbf{\emph{y}} & \textbf{\emph{z}} \\
\midrule
SN1 & 11.7 & 13.5 & 10.2 & 5.4   & 5.3   & 5.4 \\
SN2 & 20.7 & 20.2 & 20.4 & 7.2   & 6.7   & 7.0 \\
SN3 & 12.0 & 12.4 & 12.3 & 21.1  & 20.6  & 21.0 \\
SN4 & 8.0  & 7.0  & 7.0  & 210.0 & 207.2 & 197.0 \\
SN5 & 7.1  & 7.0  & 6.2  & 139.0 & 135.6 & 137.5 \\
\bottomrule
\end{tabularx}
\end{table}

\begin{figure}[H]

\includegraphics[width=\textwidth]{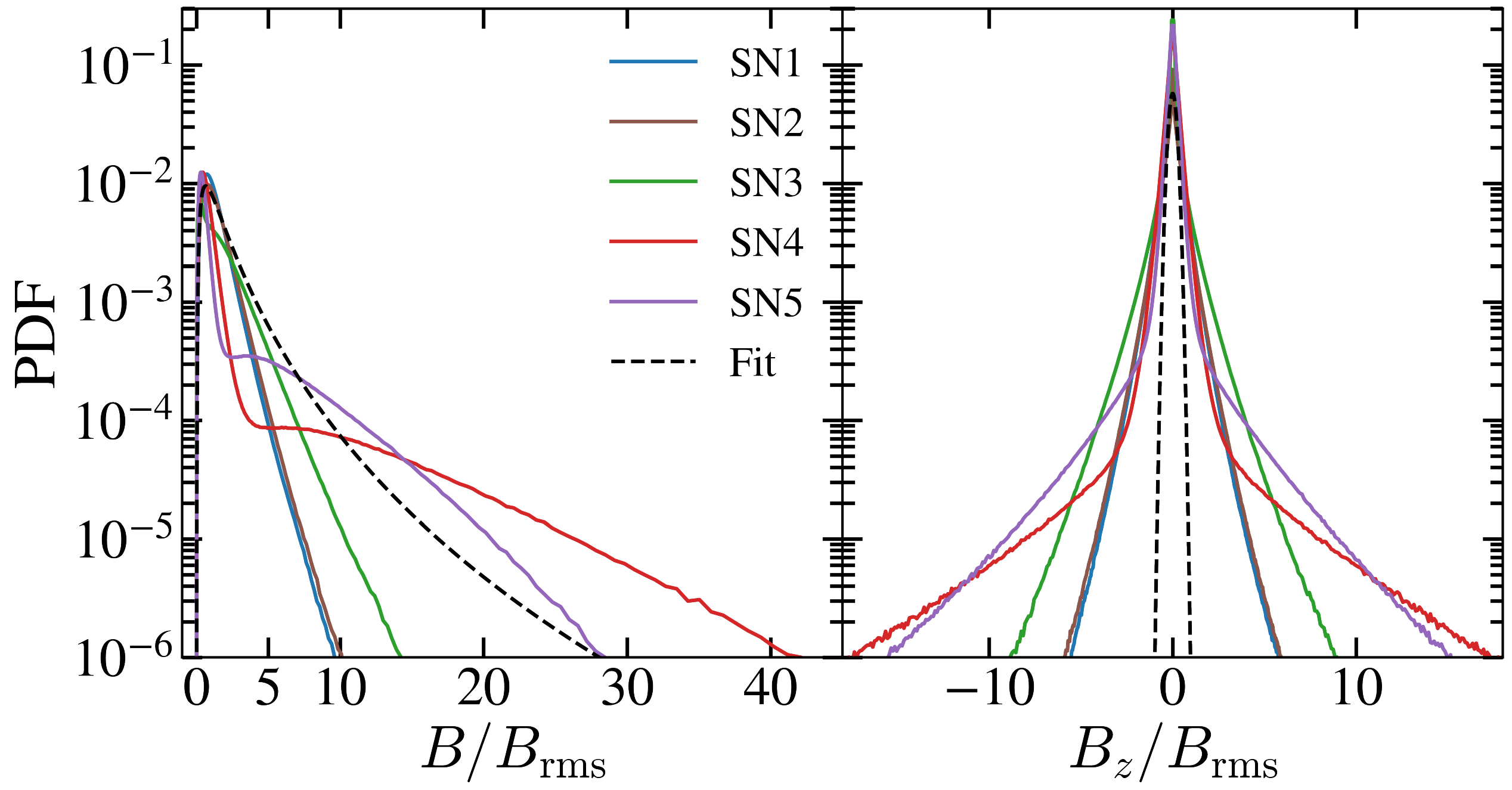}
\caption{Corresponding PDFs of $B/\brms$ (\textbf{left panel}) 
and $B_{z}/\brms$ (\textbf{right panel}). {The black dashed curve in the left 
panel shows a representative log-normal fit to the fiducial run of SN2 over $6\times10^{-5}\leq B/\brms\leq17.5$, with $\sigma=0.88\pm0.007$ and $R^2=0.97$, whereas that in the right panel shows a representative Gaussian fit over $-5.86\leq B_z/\brms\leq5.82$, with $\sigma=0.21\pm0.007$ and $R^2=0.85$.}}
\label{fig:pdfs_mag}
\end{figure}

In simulations of fluctuation dynamos in driven, isothermal turbulence, the PDFs of the total magnetic field strength are often found to be approximately log-normal, reflecting the effect of random, turbulent stretching and resulting amplification (e.g., \citep{Scheko+04,Seta+20,SF21a}). Figure \ref{fig:pdfs_mag} shows that a broadly similar behaviour persists in the SN-driven, 
multiphase ISM considered here. The left panel presents the PDFs of the total magnetic field strength, while the right panel shows the PDFs of $B_{z}/\brms$, for runs SN1--SN5. The PDFs of $B/\brms$ 
retain a broadly log-normal distribution (black dashed curve), particularly for SN1--SN3, consistent with magnetic amplification driven by repeated turbulent stretching and shock compression. As the SN rate increases, however, the distributions broaden and develop increasingly extended high-field tails, indicating enhanced magnetic intermittency and a greater prevalence of strongly magnetised structures.

Notably, in the runs with vigorous SNe activity, SN4 and SN5, the PDFs exhibit an initial suppression at intermediate field strengths, followed by pronounced extended tails reaching $B \approx$ (30--40)$\brms$, suggesting that magnetic amplification becomes increasingly inhomogeneous in the highly turbulent medium. This behaviour likely reflects the co-existence of weakly magnetised diffuse hot gas and localised regions of intense magnetic amplification generated by repeated shock interactions and compressive turbulent motions. The former may account for the rapid decline of the PDF away from its low-field peak, whereas the latter can give rise to localised, strongly magnetised structures that produces the extended high-field tail. Such a scenario is consistent with the nearly volume-filling hot phase in these runs, where overlapping SN remnants produce a strongly intermittent and spatially segregated magnetic 
field structure.

The PDFs of $B_{z}/\brms$ shown in the right panel further reinforce this picture. In agreement with what is obtained in isothermal simulations of fluctuation dynamos, the distributions here also exhibit clear non-Gaussian behaviour with pronounced heavy tails, particularly in runs SN4 and SN5. These characterise rare and intense magnetic structures. This is further supported by the values of $\kappa$ shown in Table \ref{tab:kurtosis_1}. 
The excess kurtosis of the magnetic-field components is $\kappa\sim5$--$7$ in SN1--SN2 and increases to $\sim$$21$ in SN3, before rising dramatically to $\sim$$197$--$210$ in SN4 and $\sim$$136$--$139$ in SN5. Thus, unlike the PDFs of $v_{i}/\vrms$, where $\kappa$ decreases in SN4 and SN5, the magnetic-field components become substantially more intermittent in the high-SN-rate runs. This suggests that while the velocity field becomes more volume-filling and statistically smoother, magnetic amplification becomes increasingly 
localised and intermittent, likely concentrated within shocked interfaces and regions of intense turbulent stretching embedded within the hot background.

In summary, these results demonstrate that magnetic field amplification in the SN-driven ISM is intrinsically intermittent, with increasingly extreme magnetic fluctuations generated at higher SN rates. 

\subsection{PDFs of Magnetic Field in Different Phases} 
\label{sec:pdfs_mag_phases}

The dependence of the PDFs of magnetic field on the SN rate, together 
with the emergence of highly extended tails in the strongly driven runs, suggests 
that field amplification may be closely linked to the underlying multiphase structure of the ISM. Since the cold, warm, and hot phases differ substantially in density, compressibility, cooling efficiency, and shock interaction history, the evolution of magnetic fields could be different within each phase. In particular, the nearly volume-filling hot phase in the high-SN-rate runs coexists with localized dense structures that can undergo strong compressive amplification, potentially giving rise to distinct magnetic field statistics in different thermal environments. It is therefore worthwhile to explore the PDFs of the magnetic field separately 
within each phase. 

\begin{figure}[H]
    \includegraphics[width=\textwidth]{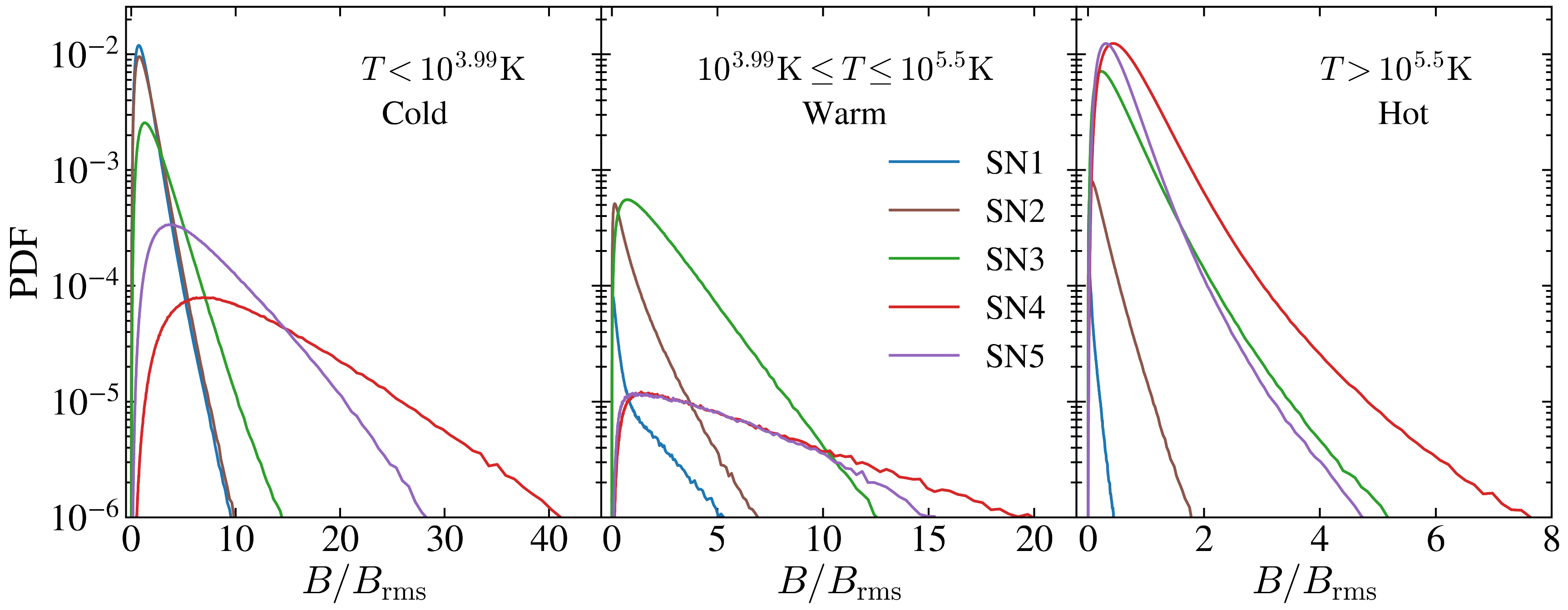}
    \caption{PDFs of the normalized magnetic field strength, $B/B_{\rm rms}$, measured separately in the cold (\textbf{left}), warm (\textbf{middle}), and hot (\textbf{right}) phases of the ISM for runs SN1--SN5.}
    \label{fig:pdfs_bbrms_phases}
\end{figure}

\begin{figure}[H]
    \includegraphics[width=\textwidth]{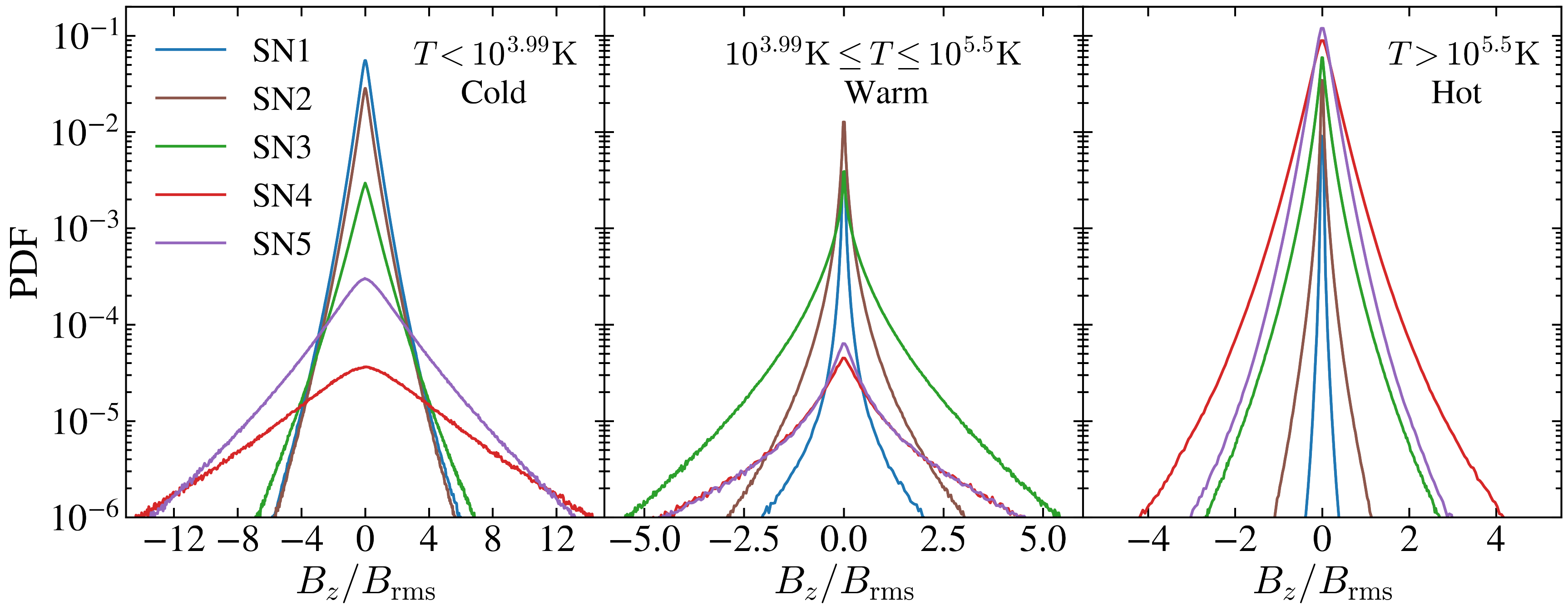}
    \caption{PDFs of the normalized vertical magnetic field component, 
    $B_{z}/B_{\rm rms}$, measured separately in the cold (\textbf{left}), warm
    (\textbf{middle}), and hot (\textbf{right}) phases of the ISM for runs SN1--SN5.}
    \label{fig:pdfs_bz_phases}
\end{figure}

In this regard, Figures \ref{fig:pdfs_bbrms_phases} and \ref{fig:pdfs_bz_phases} show the PDFs of $B/\brms$ and $B_{z}/\brms$, respectively, measured separately in the cold (left panel), warm (middle panel), and hot (right panel) phases of the ISM. In all phases, the distributions of $B/\brms$ retain a broadly log-normal character. However, the distributions show strong phase dependence that becomes increasingly pronounced at high SN rates.

\unskip

For example, in the hot phase, the PDFs of $B/\brms$ peak at relatively modest field strengths, $B/\brms \lesssim 1$, with probabilities of order $\sim$$10^{-2}$, while stronger fields reaching $B/\brms \approx 8$ occur much more rarely. This suggests that the hot, volume-filling medium is predominantly permeated by moderate-rms-strength magnetic fields. In contrast, the cold and warm phases exhibit significantly broader distributions with highly extended tails, particularly in the high-SN-rate runs SN4 and SN5. In the cold phase, these tails extend to $B/\brms$$\sim$$30$--$40$, while in the warm phase they reach $\sim$$15$--$20$, albeit with very low probabilities ($\sim$$10^{-6}$). Thus, although such extreme fields are rare, the strongest magnetic amplification occurs preferentially in dense, compressed regions rather than in the diffuse hot gas. The reduced peak amplitudes and broader distributions seen in the cold and warm phases for SN4 and SN5 further imply enhanced intermittency and stronger spatial variations in the magnetic field strength.

The PDFs of $B_{z}/\brms$ further highlight the strongly phase-dependent nature 
of magnetic intermittency in the SN-driven ISM. While the distributions remain 
approximately symmetric about zero, they exhibit pronounced departures from 
Gaussianity, with substantial variations in their central peaks and extended tails across phases and runs. In SN1--SN3, the cold phase has excess kurtosis $\kappa_{\rm c}$$\sim$$4$--$5$, whereas substantially larger values occur in the warm and hot phases, reaching $\kappa_{\rm w}=35.0$ in SN1 and $\kappa_{\rm h}=19.1$ in SN2 (Table \ref{tab:bz_brms_phase}). These non-Gaussian distributions are indicative of intermittent magnetic fluctuations associated with shock interactions and turbulent stretching. The warm phase, in particular, shows the largest kurtosis values ($\kappa_{\rm w}$), suggesting that it hosts a substantial fraction of the intermittent magnetic fields in the moderately driven runs.
\begin{table}[H]

\caption{Excess kurtosis $\kappa$ values from the time-averaged PDF of 
$B_z/B_{\rm rms}$ in the saturated phase, in different phases. 
\label{tab:bz_brms_phase}}
\begin{tabularx}{\textwidth}{LCCC}
\toprule
\textbf{Run} & \boldmath{$\kappa_{\rm c}$} \textbf{(Cold)} & \boldmath{$\kappa_{\rm w}$} \textbf{(Warm)} & \boldmath{$\kappa_{\rm h}$} \textbf{(Hot)} \\
\midrule
SN1 & 5.22 & 35.0 & 9.37 \\
SN2 & 5.26 & 23.8 & 19.1 \\
SN3 & 4.04 & 8.64 & 10.4 \\
SN4 & 0.68 & 1.51 & 6.0 \\
SN5 & 2.45 & 2.03 & 5.56 \\
\bottomrule
\end{tabularx}
\end{table}

A qualitatively different behaviour emerges in the more vigorously driven runs SN4 and SN5. In these runs, we find that the central peaks of the PDFs in the cold and warm phases decrease substantially, while the distributions simultaneously broaden and develop extended tails reaching very large values of $B_{z}/\brms$. This could be due to increasingly sparse and localised magnetic amplification in these phases. Although rare, dense shocked structures may still host extremely strong magnetic fields, they occupy only a small fraction of the total volume once the ISM transitions to a nearly volume-filling hot medium. Consequently, the probability associated with moderate magnetic fluctuations decreases, producing flatter distributions with reduced 
peak amplitudes. This also explains the comparatively smaller excess kurtosis 
$\kappa_{\rm c,w}$$\sim$$0.7$--$2.5$ in the cold and warm phases of SN4 and SN5. 

In contrast, the hot phase develops a more prominent central peak and retains 
comparatively larger kurtosis values $\kappa_{\rm h}\sim5.5\text{--}6$ in SN4 and 
SN5, consistent with the hot gas dominating the bulk magnetic-field statistics in 
the strongly driven regime. Taken together, these results suggest that while the 
hot phase hosts the bulk of the volume-filling magnetic field with strengths 
$B/\brms$$\sim$$1$, the strongest magnetic amplification occurs within 
localised cold and warm structures, where compressive amplification likely 
becomes increasingly important due to strong radiative cooling and large density 
enhancements. Meanwhile, the warm and hot phases appear to be shaped more 
strongly by turbulent stretching associated with the volume-filling 
SN-driven turbulence.

Finally, a comparison of Tables \ref{tab:kurtosis_1} and \ref{tab:bz_brms_phase} reveals an important difference between the overall and phase-wise magnetic-field statistics. In SN4 and SN5, the excess kurtosis of $B_{z}/\brms$ computed over the entire domain is substantially larger than that obtained within individual ISM phases. Thus, it is plausible that the large overall kurtosis is strongly influenced by the superposition of phase-wise distributions with different variances and volume fractions. Therefore, while the magnetic field exhibits intermittency across the multiphase medium, the large overall kurtosis does not necessarily imply equally strong intermittency within each individual phase.

\subsection{Energy Spectra}
\label{sec:spectra}

SNe inject energy and momentum over a broad range of spatial scales 
and over extended periods of time, driving a complex interaction between expanding remnants, turbulent motions, and the multiphase ISM. How is this injected energy distributed across scales? At what scales do the velocity, kinetic and magnetic energies peak? How does the relative importance of solenoidal and compressive motions change with the SN driving rate? To address these questions, we compute the shell-integrated one-dimensional velocity, kinetic and magnetic energy spectra, defined as 
\EQA
E_{\rm v}(k) &= \frac{1}{2} k^{2}\int\vv(\kk)\cdot\Tilde{\vv}(\kk)\,d\Omega_{k}, \label{eqn:vps} \\
E_{\rm k}(k) &= \frac{1}{2} k^{2}\int\ww(\kk)\cdot\Tilde{\ww}(\kk)\,d\Omega_{k}, \label{eqn:keps} \\
E_{\rm m}(k) &= \frac{1}{2} k^{2} \int \BB(\kk)\cdot\Tilde{\BB}(\kk)\,d\Omega_{k}, \label{eqn:meps}
\ENA
where $\vv(\kk)$ and $\BB(\kk)$ are the Fourier transforms of velocity and magnetic fields, respectively, while $\ww(\kk)$ is the Fourier transform of the density-weighted velocity field $\ww \equiv \sqrt{\rho}\vv$ \citep{Lele94, KNPW07}. The corresponding quantities denoted by a tilde are their complex conjugates, and $d\Omega_k$ denotes the differential solid angle in Fourier space at fixed $k$. The use of $\ww=\sqrt{\rho}\vv$ is particularly relevant 
here because $|\ww|^{2}=\rho v^{2}$, and hence its spectrum is directly related to the kinetic-energy distribution across scales.

We further decompose the velocity field into compressive $\vv_{||}$ ($\nabla \times \vv_{||} = 0$) and solenoidal $\vv_{\perp}$ ($\nabla \cdot \vv_{\perp} = 0$) components using the Helmholtz decomposition in Fourier space, thereby obtaining the compressive $E^{v}_{\rm comp}(k)$ and solenoidal 
$E^{v}_{\rm sol}(k)$ velocity energy spectra. Since the unweighted velocity field is volume-weighted and can therefore be strongly influenced by the volume-filling hot gas despite its negligible $f^{\rm h}_{M}$, we similarly decompose $\ww$ into solenoidal and compressive components satisfying $\nabla\cdot\ww_{\rm sol}=0$ and $\nabla\times\ww_{\rm comp}=0$, respectively. Their orthogonality provides an additive decomposition of the kinetic-energy spectrum, $E_{\rm k}=E^{k}_{\rm sol}+E^{k}_{\rm comp}$. In the following subsection, we use these spectra to determine the relative fractions contained in the respective modes.

\begin{figure}[H]

\includegraphics[width=0.8\textwidth]{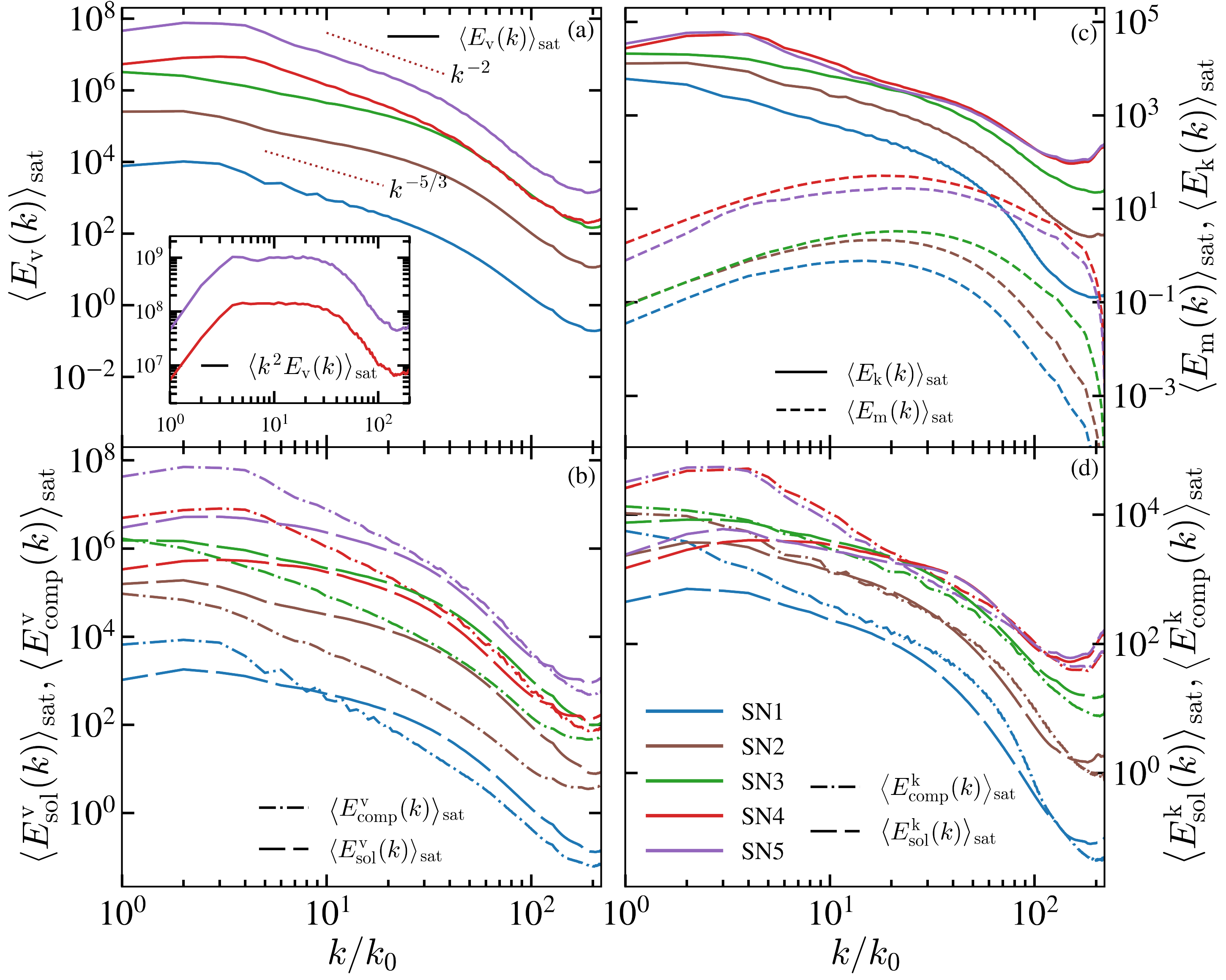}
\caption{Time-averaged velocity, kinetic, and magnetic energy spectra for runs SN1--SN5 during the saturated phase of magnetic energy evolution. Panel (\textbf{a}): Velocity spectra, $E_{\rm v}(k)$, with the inset showing the compensated spectra, $k^{2}E_{\rm v}(k)$, for SN4 and SN5. Panel (\textbf{b}): Solenoidal, $E^{v}_{\rm sol}(k)$ (dashed lines), and compressive, $E^{v}_{\rm comp}(k)$ (dash-dotted lines), components of the velocity spectra. Panel (\textbf{c}): Kinetic energy spectra, $E_{\rm k}(k)$ (solid lines), constructed 
from $\ww=\sqrt{\rho}\vv$, and magnetic energy spectra, $E_{\rm m}(k)$ (dashed lines). Panel (\textbf{d}): Corresponding solenoidal, $E^{k}_{\rm sol}(k)$ (dashed lines), and compressive, $E^{k}_{\rm comp}(k)$ (dash-dotted lines), components of the kinetic energy spectra. The spectra are averaged over multiple snapshots during the saturated phase. The dotted lines indicate reference slopes of $k^{-2}$ and $k^{-5/3}$, as labeled. Here, $k_{0}=2\pi/L$ is the smallest wavenumber of the computational domain.}
\label{fig:pow_spec}
\end{figure}

Figure \ref{fig:pow_spec} shows the time-averaged velocity, kinetic, and magnetic energy spectra during the saturated phase of magnetic-energy evolution for runs SN1--SN5. Panel (a) shows the velocity spectra, $E_{\rm v}(k)$ while panel (b) shows the corresponding spectra of $E^{v}_{\rm sol}(k)$ (long dashed) and $E^{v}_{\rm comp}(k)$ (dash dotted). We find that several important trends emerge with increasing SN rate. First, the amplitude of $E_{\rm v}(k)$ systematically increase with SN rate, reflecting the larger energy injection rates and enhanced turbulent activity in the high-SN-rate runs. Second, we find that $E_{\rm v}(k)$ is concentrated predominantly on the largest resolved scales, attaining peak values over $k/k_{0} $$\sim$$ 1$--$4$. Particularly for SN2 and SN3, $E_{\rm k}(k)$ exhibits its highest amplitudes at the lowest resolved wave numbers ($k/k_{0} $$\sim$1--2), while for SN4 and SN5, the peak is at 
$k/k_{0} $$\sim$$ 4$\endnote{Since the Fourier modes are discrete in a periodic
domain, the spectra are only coarsely sampled at the smallest wave numbers.}. This indicates that the outer scale of SN-driven turbulence in the statistically steady state across all the runs is $\ell_{\rm out} \approx$ 60--171$\pc$. Over the intermediate-wavenumber range $k/k_{0}$$\sim$4--25, power-law fits $E_{\rm v}(k)\propto k^{\alpha}$ yield $\alpha=-1.80\pm0.07$, 
$-1.27\pm0.03$, and $-1.18\pm0.01$ for SN1--SN3, respectively. The corresponding 
spectra of SN4 and SN5 in the range $6\lesssim k/k_{0}\lesssim30$ are $\alpha=-2.03\pm0.01$ and $-2.04\pm0.04$, respectively. This is broadly consistent with a $k^{-2}$ dependence, as further illustrated by the compensated spectra $k^{2}E_{\rm v}(k)$ shown in the inset. Such a steep velocity spectrum suggests an increasing contribution from shocks and strong compressive motions in the highly SN-driven runs. However, because of the limited numerical resolution, these fitting intervals span only a factor of a few in wavenumber. The dominance of compressive motions is further supported by the spectra of $E^{v}_{\rm sol}(k)$ and $E^{v}_{\rm comp}(k)$ shown in panel (b). Here, we find that runs SN1--SN3 are dominated by solenoidal motions over much of the resolved range, whereas SN4 and SN5 exhibit substantially stronger compressive contributions that dominate over a broad range of scales, consistent with the increasingly shock-dominated structure of the ISM at high SN rates.

In contrast, the peak of $E_{\rm m}(k)$ lies at significantly smaller scales, around $k/k_{0} $$\sim$$ 10$--$30$, as shown by the dashed curves in panel (c). This is characteristic of fluctuation dynamos where magnetic fields are amplified most efficiently below the energy-containing scales of the flow through a combination of random stretching and compression. The magnetic spectra also become progressively broader and more energetic toward SN4 and SN5, indicating increasingly efficient magnetic amplification where SN activity is more vigorous. Over intermediate scales, $E_{\rm m}(k)$ exhibits slopes shallower than $E_{\rm v}(k)$, suggesting a scale-by-scale transfer of magnetic energy through nonlinear interactions. Together with the extended high-field tails of the magnetic-field PDFs discussed earlier, the shift of magnetic power toward smaller scales is consistent with an increasingly inhomogeneous magnetic field containing localised regions of strong amplification, particularly in SN4 and SN5.

The solid curves in panel (c) show the corresponding kinetic-energy spectra, 
$E_{\rm k}(k)$, constructed from the density-weighted velocity $\ww=\sqrt{\rho}\vv$. These are complementary to $E_{\rm v}(k)$ in the sense that while $E_{\rm v}(k)$ gives equal weight to velocity fluctuations irrespective of density and is therefore strongly influenced by the volume-filling hot gas, $E_{\rm k}(k)$ weights the velocity fluctuations by the local density, thereby enhancing the contribution from denser regions. Consequently, 
$E_{\rm k}(k)$ differs noticeably from $E_{\rm v}(k)$. Over $5\lesssim k/k_{0}\lesssim14$, fits of the form $E_{\rm k}(k)\propto k^{\beta}$ give $\beta=-1.30\pm0.07$, $-1.17\pm0.03$, and $-0.91\pm0.01$ for SN1--SN3, and $\beta=-1.56\pm0.03$ and $-1.60\pm0.03$ for SN4 and SN5, respectively. Thus, $E_{\rm k}(k)$ of SN4 and SN5 are much closer to a $k^{-5/3}$ dependence than their $k^{-2}$-like velocity spectra. This difference highlights the role of the strong density fluctuations in a multiphase medium. Here, density-weighting redistributes the kinetic-energy power across scales. Hence, a $k^{-2}$-like velocity spectrum does not necessarily imply the same scaling for the kinetic-energy spectrum. 

Panel (d) shows the corresponding solenoidal and compressive components of 
$E_{\rm k}(k)$. It is worthwhile to compare the different curves to that shown in panel (b) for the different runs. For example, density-weighting appreciably modifies the relative contributions of solenoidal and compressive components in SN1--SN3. In SN1, $E^{k}_{\rm comp}(k)$ is generally larger than $E^{k}_{\rm sol}(k)$, whereas the two components are comparable over most scales in SN2 and SN3. This difference could arise due to the fact that Helmholtz decomposition of $\sqrt{\rho}\vv$ depends not only on the velocity field but also on density fluctuations and their correlation with the flow. On the other hand, we find that the compressive character of runs SN4 and SN5 persists even after density-weighting. In these runs, $E^{k}_{\rm comp}(k)$ dominates over 
$E^{k}_{\rm sol}(k)$ up to $k/k_{0} \approx 20$, qualitatively similar to the spectra obtained by decomposition of $\vv$ in panel (b). Thus, while density weighting modifies the solenoidal--compressive balance in SN1--SN3, the compressive dominance of SN4 and SN5 is a robust feature of both the velocity and kinetic-energy distributions.

\begin{figure}[H]

\includegraphics[width=0.8\textwidth]{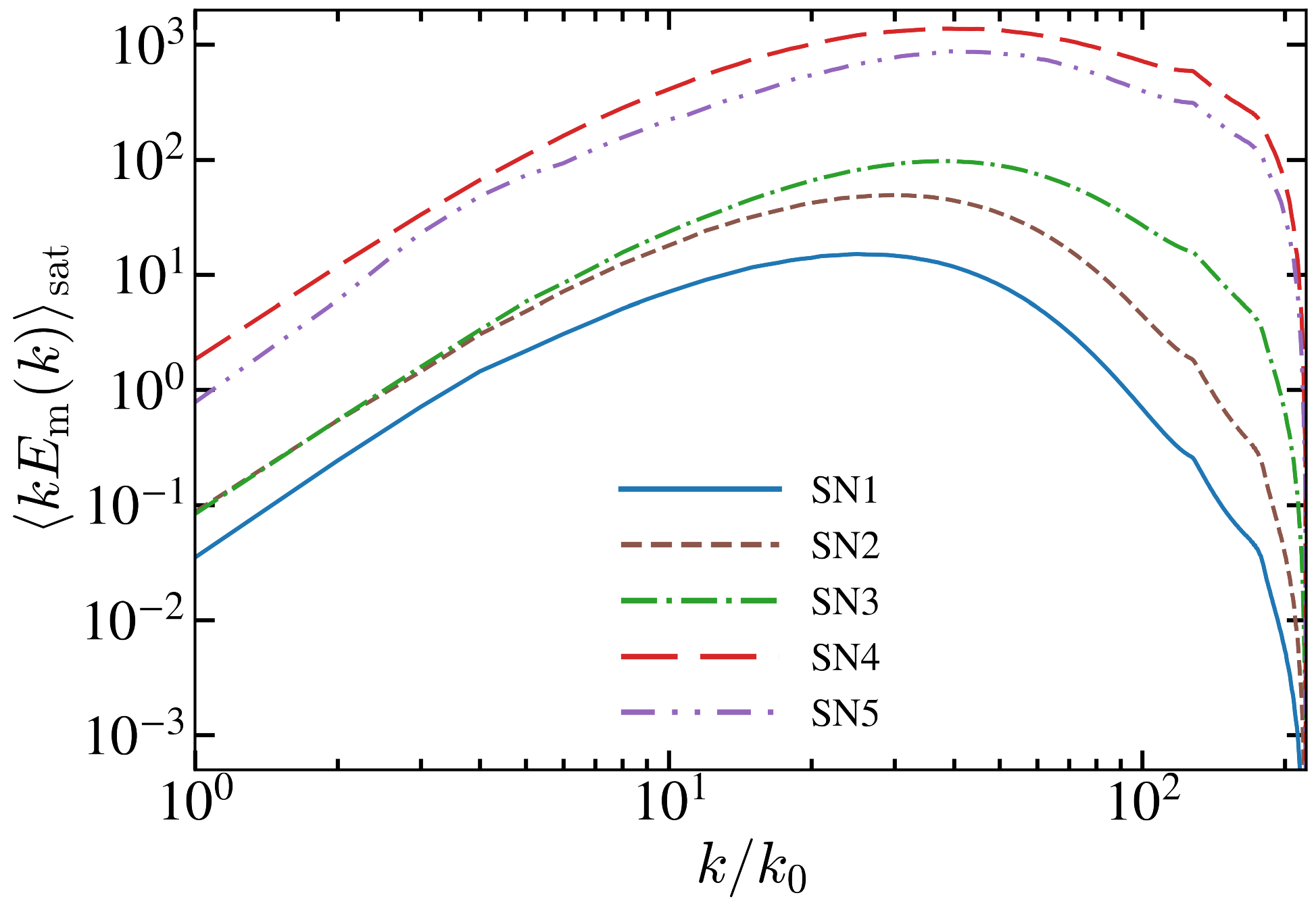}
\caption{Spectra of $\langle kE_{\rm m}(k)\rangle_{\rm sat}$ for runs SN1--SN5. Here, $k_{0}=2\pi/L$ is the smallest wavenumber of the computational domain.}
\label{fig:spec_kem}
\end{figure}

To identify the characteristic scale containing most of the magnetic energy, we show the time-averaged spectra of $kE_{\rm m}(k)$ for runs SN1--SN5 in Figure \ref{fig:spec_kem}. The spectra peak at $k/k_{0}\simeq 25$, $30$, $40$, $40$, and $40$ for SN1--SN5, respectively, corresponding to spatial scales $\sim$$10, 9, 6, 6$, and $6\pc$. These scales characterise where the magnetic energy per logarithmic interval in wave number is largest, and are therefore representative of the magnetic-energy-containing scales in the simulations. They are substantially smaller than the outer scales of the velocity 
field ($\sim$$60$--$171\pc$), demonstrating a clear separation between the scales containing most of the turbulent and magnetic energies.

\subsection{Solenoidal Fraction, Integral Scales and Vorticity}
\label{sec:solfrac}

To further characterise the relative importance of solenoidal and compressive components seen in $E_{\rm sol}$ and $E_{\rm comp}$ spectra, we compute the solenoidal fraction 
\EQ
\chi_{\rm sol}=\frac{\int E_{\rm sol}(k)\,dk}
{\int [E_{\rm sol}(k)+E_{\rm comp}(k)]\,dk},
\EN
using both the velocity and density-weighted kinetic energy spectra and denote them as $\chi^{v}_{\rm sol}$ and $\chi^{k}_{\rm sol}$, respectively. The former measures the solenoidal contribution to the velocity fluctuations, while the latter measures the fraction of kinetic energy associated with solenoidal motions. The corresponding time-averaged values in the saturated phase are listed in Table \ref{tab:SN_lscales}.
\begin{table}[H]

\caption{Time-averaged values of the solenoidal fractions computed from the velocity ($\chi^{v}_{\rm sol}$) and density-weighted kinetic-energy ($\chi^{k}_{\rm sol}$) spectra, the normalized rms vorticity $\omega'_{\rm rms}=\omega_{\rm rms}/(\vrms/\ell_{\rm out})$, and the ratio of the velocity to magnetic integral scales during the saturated phase. The final column lists the adopted outer scale, $\ell_{\rm out}$, used to normalize 
$\omega_{\rm rms}$. The quoted uncertainties represent the $1\sigma$ temporal 
variation about the mean over the sampled snapshots.}
\label{tab:SN_lscales}
\begin{tabularx}{\textwidth}{LCCCCC}
\toprule
\textbf{Runs} &
\boldmath{$\langle \chi^{v}_{\rm sol} \rangle_{\rm sat}$ }&
\boldmath{$\langle \chi^{k}_{\rm sol} \rangle_{\rm sat}$} &
\boldmath{$\left\langle \omega'_{\rm rms}\right\rangle_{\rm sat}$} &
\boldmath{$\langle \ell^{V}_{\rm int}/\ell^{M}_{\rm int}\rangle_{\rm sat}$} & \boldmath{$\ell_{\rm out}$} \textbf{[pc]}\\
\midrule
SN1 & $0.47 \pm 0.12$ & $0.32 \pm 0.08$ & $26.0\pm4.5$ & $4.8 \pm 0.5$ & 128\\
SN2 & $0.72 \pm 0.15$ & $0.42 \pm 0.09$ & $47.0\pm40.0$ & $4.4 \pm 0.8$ & 171\\
SN3 & $0.73 \pm 0.06$ & $0.54 \pm 0.05$ & $55.0\pm8.0$ & $6.2 \pm 0.7$ & 171\\
SN4 & $0.12\pm0.04$ & $0.24 \pm 0.05$ & $9.0\pm0.8$ & $6.4 \pm 0.4$ & 64\\
SN5 & $0.13 \pm 0.02$ & $0.26 \pm 0.03$ & $9.0\pm1.0$ & $6.8 \pm 0.5$ & 64\\
\bottomrule
\end{tabularx}
\end{table}

Both measures show the same broad trend with the change in SN rate. The solenoidal contribution is largest in SN2--SN3, whereas SN4--SN5 show a pronounced shift towards compressive motions, consistent with their $E_{\rm sol}$ and $E_{\rm comp}$ spectra. The larger solenoidal fractions in SN2 and SN3 indicate efficient generation of vortical motions from the predominantly compressive SN driving. In contrast, the decreased 
values of both $\langle\chi^{v}_{\rm sol}\rangle$ and 
$\langle\chi^{k}_{\rm sol}\rangle$ for SN4 and SN5 shows that 
vigorously driven turbulence becomes increasingly dominated by compressive motions as the ISM approaches a nearly volume-filling hot state. This is also broadly consistent with the phase-separated magnetic-field statistics discussed earlier, where strong magnetic fields become increasingly localised within dense shocked structures embedded in the hot, turbulent background.

Further, density-weighting changes the relative importance of the solenoidal and compressive components. This is evident from the fact that $\langle\chi^{k}_{\rm sol}\rangle <\langle\chi^{v}_{\rm sol}\rangle$ for 
SN1--SN3, while for SN4--SN5 it increases from $\simeq$0.12--0.13 to $\simeq$0.24--0.26. Nevertheless, SN4--SN5 remain substantially more compressive than SN1--SN3. Thus, the two measures address complementary aspects of the underlying flow. While $\chi^{v}_{\rm sol}$ characterises the solenoidal--compressive nature of the velocity field, $\chi^{k}_{\rm sol}$ quantifies how the balance is modified when different regions of the multiphase medium are weighted according to their contribution to the kinetic energy.

The trend in $\langle\chi^{v}_{\rm sol}\rangle$ is also reflected in the normalised rms vorticity, $\omega'_{\rm rms}=\omega_{\rm rms}/(v_{\rm rms}/\ell_{\rm out})$ listed in Table \ref{tab:SN_lscales}. We estimate $\ell_{\rm out}$ from the peak of $E_{\rm v}(k)$ which occurs at $k/k_{0} \simeq 2$ for SN1 yielding 
$\ell_{\rm out}\simeq128\pc$. For SN2--SN3, we adopt $k/k_{0}\simeq1.5$, corresponding to $\ell_{\rm out}\simeq171\pc$. 
For SN4--SN5, the peak at $k/k_{0}\simeq4$ gives $\ell_{\rm out}\simeq64\pc$. 
We find that the sharp decline in $\langle\chi^{v}_{\rm sol}\rangle$ from 
SN3 to SN4-SN5 is accompanied by a reduction in 
$\langle\omega'_{\rm rms}\rangle$, indicating that the flow becomes 
progressively less efficient at generating vortical motions as compressive 
motions become dominant. In our setup, magnetic fields are likely to be amplified by a combination of random stretching and compression. Moreover, in compressible flows, the stretching term is also influenced by compressive motions which could either enhance or reduce the magnetic energy, depending on the sign of $\nabla\cdot\vv$ and the local flow geometry \citep{NSV26}. Thus, the simultaneous decrease in $\langle\chi^{v}_{\rm sol}\rangle$ and $\langle\omega'_{\rm rms}\rangle$ suggest that volume-filling vortical turbulence becomes progressively less important in SN4 and SN5, while magnetic field amplification may become increasingly influenced by local compression within dense shocked structures embedded in the nearly volume-filling hot medium.

It is also useful to further quantify the characteristic spatial scales of the velocity and magnetic fluctuations through their respective integral scales. We compute these from the velocity and magnetic energy spectra as
\EQ
\ell^{V}_{\rm int} = 2\pi\frac{\int E_{\rm v}(k) k^{-1} dk}{\int E_{\rm v}(k) dk}, \qquad
\ell^{M}_{\rm int} = 2\pi\frac{\int E_{\rm m}(k) k^{-1} dk}{\int E_{\rm m}(k) dk}.
\label{eqn}
\EN
Their ratio provides insight on the scale separation between the turbulent motions and the amplified magnetic field. Accordingly, we list the time-averaged values of their ratio, $\ell^{V}_{\rm int}/\ell^{M}_{\rm int}$ in the saturated phase in Table \ref{tab:SN_lscales}.
We find that $\ell^{M}_{\rm int}$ is consistently smaller than $\ell^{V}_{\rm int}$, with $\langle\ell^{V}_{\rm int}/\ell^{M}_{\rm int}\rangle\simeq 4.4$--$6.8$ across all the runs. The ratio is $\simeq$$4.4$--$4.8$ in SN1--SN2 and increases to $\simeq$$6.2$--$6.8$ in SN3--SN5, indicating a larger separation between the characteristic velocity and magnetic scales at higher SN rates. This trend is particularly interesting for SN4 and SN5, where the scale separation is largest ($\langle\ell^{V}_{\rm int}/\ell^{M}_{\rm int}\rangle \approx 6.4$--$6.8$) despite the low solenoidal fractions ($\langle\chi^{v}_{\rm sol}\rangle \approx 0.12$--$0.13$). Thus, although the velocity field in these runs become increasingly dominated by compressive motions, the magnetic field remains strongly intermittent and concentrated on substantially smaller scales, likely due to localised stretching and compression. In contrast, SN2 and SN3 exhibit both a large $\langle\chi^{v}_{\rm sol}\rangle \approx 0.7$ and significant 
scale separation, suggesting a regime in which vortical turbulent motions are likely play an important role in amplifying and sustaining magnetic fields.

\section{Results from Higher-Resolution Ideal and Non-Ideal Simulations}
\label{sec:nid_setup}

The ISM is expected to operate in a regime of large magnetic Prandtl number, 
($\Pm = \Rm/\Rey = \nu/\eta \gg 1$), although the effective viscosity and magnetic diffusivity are expected to vary between different phases due to their dependence on temperature, density, and ionisation fraction. Here, $\Rey$ and $\Rm$ are the fluid and magnetic Reynolds numbers, respectively. The ideal-MHD simulations (SN1--SN5) presented in the previous sections were intended to isolate the influence of SN driving on magnetic-field amplification and the statistical properties of the multiphase ISM, with dissipation occurring at the unresolved numerical scales. 

\textls[-15]{To further investigate these properties, we perform two additional higher-resolution simulations, 
one using ideal MHD (SN2\_HR) and the other including explicit viscosity and resistivity (SN2\_NID). The former is intended to examine the resolution dependence of the results obtained from the fiducial SN2 run, while the latter explores the evolution of the multiphase ISM and magnetic-field 
amplification in the presence of explicit diffusion in a standalone manner. Following previous studies, we adopt a representative value of $\Pm = 5$ in SN2\_NID, with $\nu = 5.0 \times 10^{24}\mathrm{cm^2\,s^{-1}}$ and 
$\eta = 1.0 \times 10^{24}\mathrm{cm^2\,s^{-1}}$ \citep{GEZR08, Gent+23}. 
Both simulations adopt the SN driving prescription, initial gas density, and other thermodynamic parameters of the fiducial SN2 run, and are performed in a computational volume of $(256\pc)^{3}$ with $400^{3}$ cells, corresponding to a physical resolution of $\Delta = 0.64\pc$ (see Table \ref{tab:setups}). While SN2\_HR retains the uniform initial magnetic-field configuration of the fiducial SN2 run, SN2\_NID employs a spatially varying initial seed field of the form $\BB = B_{0}[\sin(40\pi z), \cos(40\pi z),0]$. The diffusion terms in SN2\_NID are solved using an explicit time-stepping scheme. While a constant 
($\nu$) and ($\eta$) do not capture the full complexity of phase-dependent transport processes in the multiphase ISM, this controlled comparison allows us to investigate the effect of explicit diffusion on magnetic-field amplification and the properties of the multiphase ISM, while keeping the numerical resolution, SN driving, and other simulation parameters identical.}

\subsection{Time Evolution of Energy Densities, Volume and Mass Fractions}
\label{sec:nid_tevol_pdfs}

\begin{figure}[H]
    \includegraphics[width=0.8\textwidth]{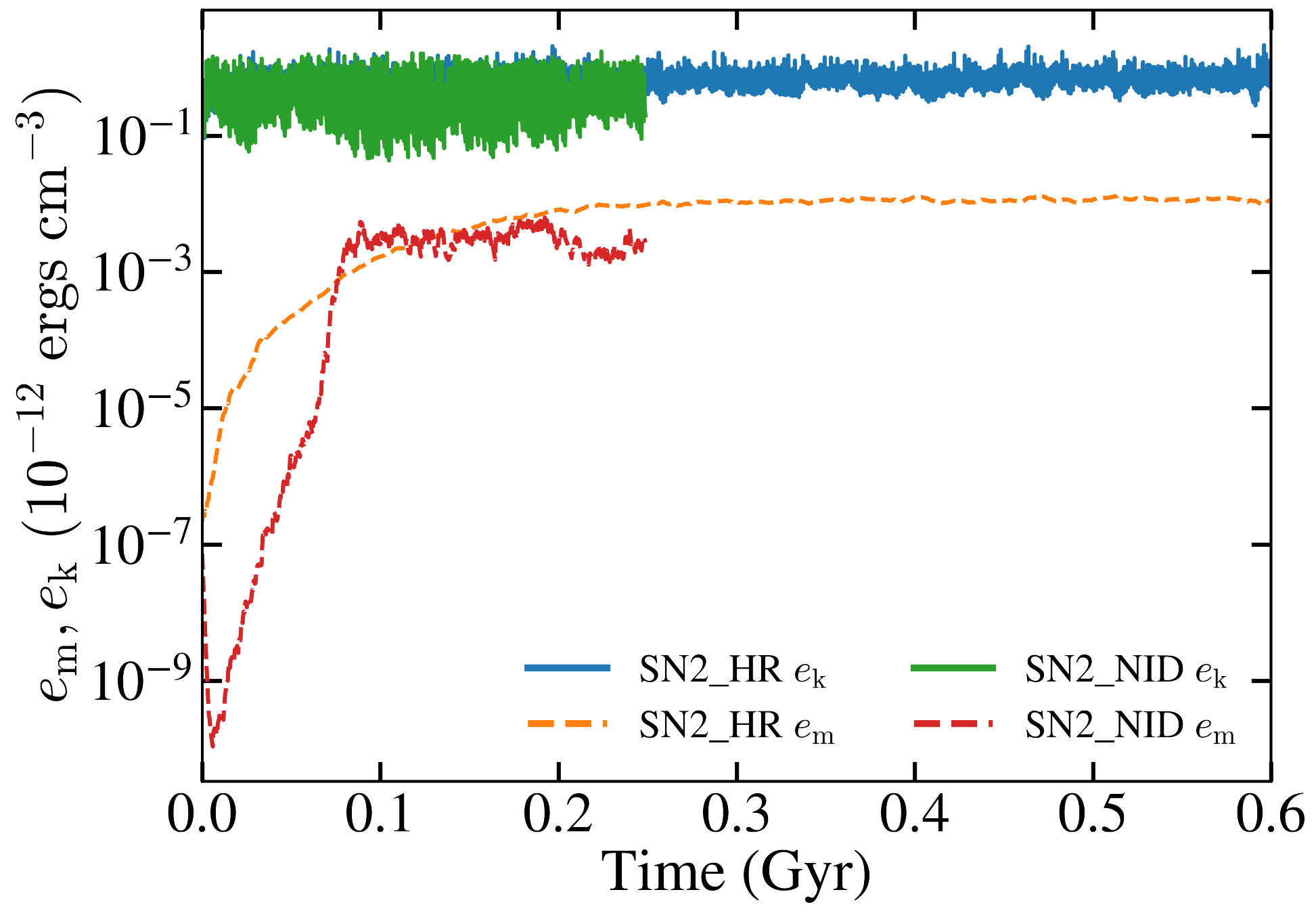}
    \caption{Time evolution of the volume-averaged kinetic ($e_{\rm k}$; solid lines) and magnetic ($e_{\rm m}$; dashed lines) energy densities for the higher-resolution $400^3$ ideal-MHD (SN2\_HR) and non-ideal MHD (SN2\_NID) simulations. The blue and yellow curves represent $e_{\rm k}$ and $e_{\rm m}$, respectively, for SN2\_HR, while the corresponding quantities for
    SN2\_NID are shown by the green and red curves.}
    \label{fig:nid_em}
\end{figure}

The time evolution of $e_{\rm k}$ and $e_{\rm m}$ for the two higher-resolution simulations is shown in Figure \ref{fig:nid_em}. Additionally, Table \ref{tab:highres_params} lists the time-averaged values of relevant physical variables in the saturated state of $e_{\rm m}$ evolution. These were computed over an interval $t = 0.4$--$0.6\Gyr$ for SN2\_HR and $t = 0.1$--$0.25\Gyr$ in SN2\_NID.

In SN2\_HR, Figure \ref{fig:nid_em} shows that $e_{\rm k}$ once again rapidly reaches a statistically steady state, while the $e_{\rm m}$ exhibits three distinct phases of evolution. Initially, $e_{\rm m}$ grows exponentially until $\sim$$0.015\Gyr$ with a growth rate $\gamma \approx 251\pm2.3\Gyr^{-1}$. 
This is followed by an intermediate phase lasting till $\sim$$0.2\Gyr$ during 
which the growth rate decreases considerably. In the time interval $t$ = 0.04--0.1$\Gyr$, we obtain $\gamma\approx39.4\pm0.1\Gyr^{-1}$. Beyond $t$$\sim$$0.2\Gyr$, $e_{\rm m}$ reaches the saturated state, with $\langle e_{\rm m}/e_{\rm k}\rangle_{\rm sat}=(1.74\pm0.06)\times 10^{-2}$, compared to $(0.92\pm0.28)\times 10^{-2}$ obtained in the fiducial $256^{3}$ SN2 run. Thus, the higher-resolution ideal SN2\_HR simulation exhibits a larger saturated magnetic-to-kinetic energy ratio, although the magnetic energy remains well below kinetic equipartition in both runs. We also obtain a higher $\langle B_{\rm rms}\rangle_{\rm sat} \approx (0.54\pm0.016)\mkG$ and 
a density-weighted rms Mach number of 
$\langle\mathcal{M}^{\rho}_{\rm rms}\rangle_{\rm sat} \approx (0.71 \pm 0.08)$.

\begin{table}[H]

\caption{Time-averaged rms velocity ($\vrms$), density-weighted rms velocity ($v^{\rho}_{\rm rms}$), rms Mach number ($\mathcal{M}_{\rm rms}$), density-weighted rms Mach number ($\mathcal{M}^{\rho}_{\rm rms}$), and rms magnetic field strength ($B_{\rm rms}$) for SN2\_HR and SN2\_NID runs during the saturated 
phase of magnetic energy evolution. The quoted uncertainties represent the $1\sigma$ temporal variation about the mean.}
\label{tab:highres_params}
\begin{tabularx}{\textwidth}{lccccc}
\toprule
\textbf{Runs} & \boldmath{$\langle \vrms\rangle_{\rm sat}$} & \boldmath{$\langle v^{\rho}_{\rm rms}\rangle_{\rm sat}$}& 
\boldmath{$\langle\mathcal{M}_{\rm rms}\rangle_{\rm sat}$} & \boldmath{$\langle\mathcal{M}^{\rho}_{\rm rms}\rangle_{\rm sat}$} 
& \boldmath{$\langle\brms\rangle_{\rm sat}$} \\
&
\boldmath{$({\rm km\,s^{-1}})$} & \boldmath{$({\rm km\,s^{-1}})$} & & & \boldmath{$(\upmu{\rm G})$} \\
\midrule
SN2\_HR  & $37\pm33$ & $9.2\pm1.4$ & $0.73\pm0.12$ & $0.71\pm0.08$ & $0.54\pm0.016$ \\
SN2\_NID & $71\pm39$ & $5.7\pm2.0$ & $0.29\pm0.13$ & $0.28\pm0.08$ & $0.28\pm0.05$ \\
\bottomrule
\end{tabularx}
\end{table}

In the non-ideal run (SN2\_NID), $e_{\rm m}$ initially undergoes an initial decay, possibly reflecting a transient adjustment to the different initial configuration of the field. Thereafter, $e_{\rm m}$ grows exponentially as the turbulent flow amplifies the seed field until $\sim$$100\Myr$, 
after which it reaches a statistically steady state with $e_{\rm m}/e_{\rm k}$$\sim$$0.02$. During the kinematic phase (5--50$\Myr$), the magnetic energy grows at a rate of $\sim$$205\pm1.5\Gyr^{-1}$. We obtain rms magnetic field strength in the saturated state $\langle\brms\rangle_{\rm sat} \approx (0.27\pm0.04)\,\upmu{\rm G}$. Thus, for our adopted values of the explicit viscosity and magnetic resistivity ($\Pm = 5$), the magnetic energy saturates well below kinetic equipartition. We also find that the turbulence is globally subsonic, with a density-weighted rms Mach number of $\langle\mathcal{M}^{\rho}_{\rm rms}\rangle_{\rm sat} \approx (0.27 \pm 0.08)$. Despite this relatively modest global Mach number, the flow exhibits strong localised intermittency, as demonstrated by the broad, non-Gaussian velocity and magnetic-field PDFs discussed below. Further, adopting 
$\vrms $$\sim$$ 71\kms$ and $\ell_{\rm out} $$\sim$$ 171\pc$ (see Section \ref{sec:nid_pspec_scales}), we obtain $\Rey \approx 750$ and $\Rm \approx 3750$.

The time-averaged values of $f_{V}$ and $f_{M}$ in the different phases for SN2\_HR and SN2\_NID are listed in Table \ref{tab:volmass_frac_hres}. These were computed in the saturated phase of $e_{\rm m}$ evolution using 21 snapshots in the interval $0.4$--$0.6\Gyr$ for SN2\_HR and 15 snapshots in the interval $0.1$--$0.25\Gyr$ for SN2\_NID. The PDFs, power spectra, integral scales, and other statistical quantities discussed in the following sections are also computed using the same sets of snapshots for the respective runs.

\begin{table}[H]

\caption{Time-averaged volume ($f_V$) and mass ($f_M$) fractions of the cold, warm, and hot phases for SN2\_HR and SN2\_NID. The quoted uncertainties represent the $1\sigma$ temporal variation about the mean during the saturated phase.
}
\label{tab:volmass_frac_hres}

\begin{adjustwidth}{-\extralength}{0cm}

\begin{tabularx}{\fulllength}{Lcccccc}
\toprule
 & \multicolumn{3}{c}{\textbf{Volume Fractions}}
 & \multicolumn{3}{c}{\textbf{Mass Fractions}} \\
\cmidrule{2-7}
\textbf{Runs} & \boldmath{$\langle f_V^{\rm c}\rangle$} & \boldmath{$\langle f_V^{\rm w}\rangle$} & \boldmath{$\langle f_V^{\rm h}\rangle$} & 
\boldmath{$\langle f_M^{\rm c}\rangle$} & \boldmath{$\langle f_M^{\rm w}\rangle$} & \boldmath{$\langle f_M^{\rm h}\rangle$} \\
\midrule
SN2\_HR & $0.80\pm0.09$ & $0.080\pm0.03$ & $0.12\pm0.08$ & $0.988\pm0.005$ & $0.012\pm0.004$ & $(7\pm6)\times10^{-4}$ \\
SN2\_NID & $0.37\pm0.06$ & $0.025\pm0.01$ & $0.60\pm0.06$ & $0.983\pm0.003$ & $0.014\pm0.002$ & $(2.4\pm0.5)\times10^{-3}$ \\
\bottomrule
\end{tabularx}
\end{adjustwidth}
\end{table}
\unskip

It is clear from the table, that $\langle f_{V}\rangle$ obtained for SN2\_HR are in good agreement with those of the fiducial $256^3$ SN2 run (see Table \ref{tab:mass_vol_frac}). This suggests that the thermal phase structure is reasonably converged over the resolutions considered here. On the other hand, SN2\_NID exhibits a substantially larger $\langle f_{V}^{\rm h}\rangle$, accompanied by a corresponding reduction in $\langle f_{V}^{\rm c}\rangle$. Despite these differences, the mass fractions remain remarkably similar in both higher-resolution runs, with more than $98\%$ of the total gas mass residing in the cold phase. This reflects the strong density contrasts between the different ISM phases, with the dense, radiatively cooled gas containing most of 
the mass, while the hot, rarefied gas occupies a substantial fraction of the volume but contributes negligibly to the total mass.

\subsection{PDFs of Velocity and Magnetic Fields} 
\label{sec:pdfs_hres}

\begin{figure}[H]
    
    \includegraphics[width=\textwidth]{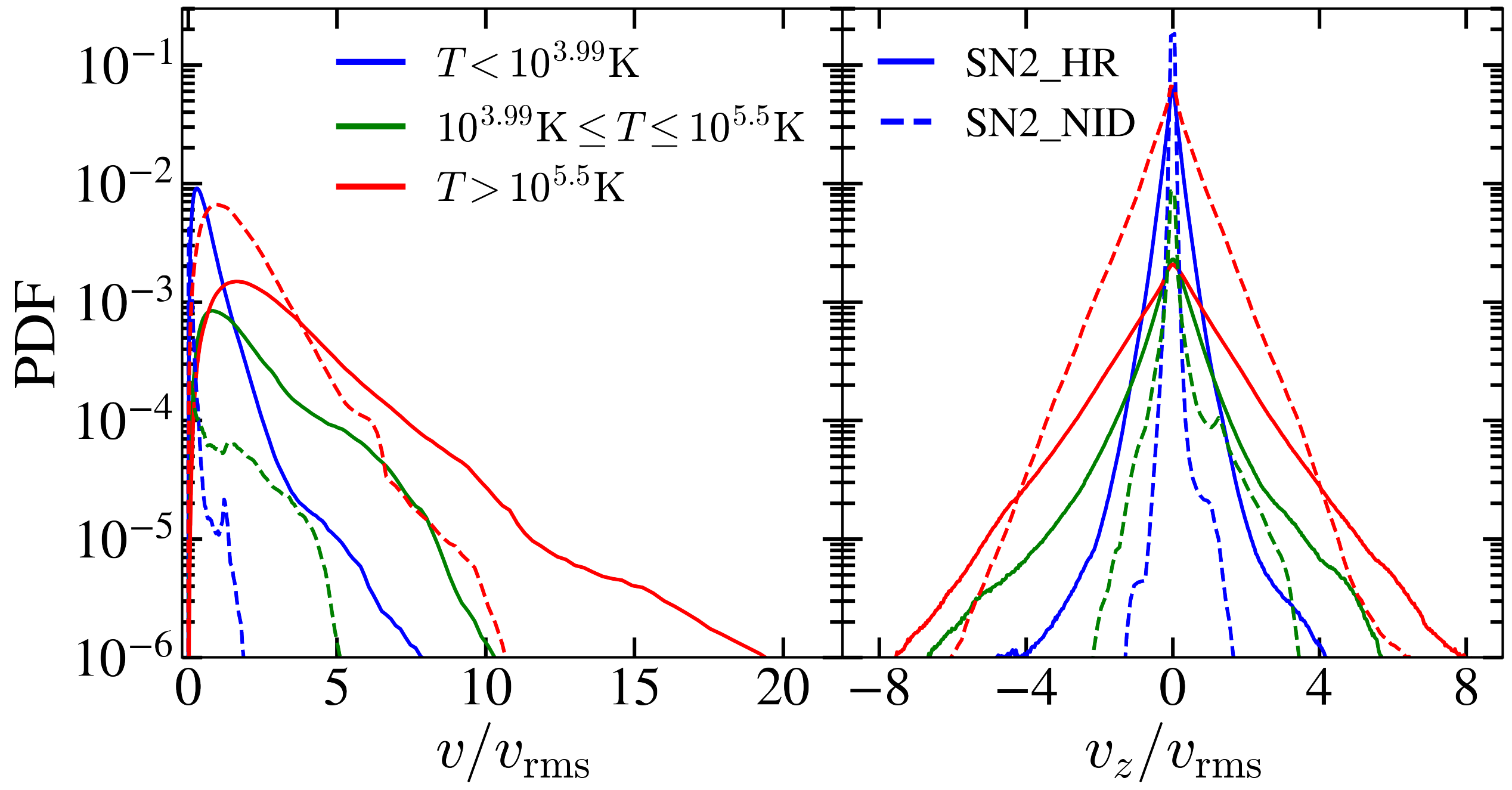}
    \caption{PDFs of $v/v_{\rm rms}$ (\textbf{left panel}) and $v_{z}/v_{\rm rms}$ (\textbf{right panel}) for SN2\_HR and SN2\_NID runs. The blue, green, and red curves correspond to the cold, warm, and hot phases of the ISM, respectively.}
    \label{fig:nid_vvz_phases}
\end{figure}

Figure \ref{fig:nid_vvz_phases} shows the PDFs of the normalized velocity magnitude ($v/\vrms$) and the vertical velocity component ($v_{z}/\vrms$) in the left and right panels, respectively, for SN2\_HR (solid curves) and SN2\_NID (dashed curves). In both runs, the PDFs exhibit a clear phase dependence, with the hot phase (red curves) displaying the broadest distributions and the most extended high-velocity tails. In particular, the hot gas 
attains velocities up to $v/\vrms$$\sim$$20$ and $\sim$$10$ in SN2\_HR and SN2\_NID, respectively. These extended tails possibly reflect the direct influence of SN explosions, which generate rapidly expanding, overpressurized hot remnants and large velocity fluctuations through localised and intermittent energy injection. The cold phase (blue curves), in contrast, is 
characterised by narrower distributions dominated by lower velocities, while the warm phase (green curves) exhibits an intermediate behaviour. 

The PDFs of $v_{z}/\vrms$ reveal similar trends, with the hot phase possessing the broadest, nearly symmetric non-Gaussian tails, extending to $v_{z}/\vrms$$\sim$$8$. The occurrence of these extended tails are indicative of intermittent velocity fluctuations generated by SN-driven turbulence. 
The non-Gaussian nature of these distributions is further quantified by the $\kappa$ values listed in Table \ref{tab:nid_kurt_phase}. We find that $\kappa$ is largest in the cold phase with $\kappa_{\rm c} $$\sim$$ 13$ and $\sim$$36$ in SN2\_HR and SN2\_NID, respectively. The corresponding values decrease through the warm phase ($\kappa_{\rm w}$$\sim$$8.4$ and $\sim$$17$) to the hot 
phase ($\kappa_{\rm h}$$\sim$$3.4$ and $\sim$$4$).

\unskip

\begin{table}[H]

\caption{Excess kurtosis $\kappa$ values from the PDFs of $v_{z}/\vrms$ and $B_{z}/\brms$ for the different thermal phases during the saturated phase of magnetic energy evolution.
\label{tab:nid_kurt_phase}}
\begin{tabularx}{\textwidth}{LCCCC}
\toprule
\textbf{Run} & \textbf{Field} & \boldmath{$\kappa_{\rm c}$} \textbf{(Cold)} & \boldmath{$\kappa_{\rm w}$} \textbf{(Warm)} & \boldmath{$\kappa_{\rm h}$} \textbf{(Hot)}\\
\midrule
SN2\_HR & $v_z/v_{\rm rms}$ & 13.44 & 8.46 & 3.43 \\
SN2\_HR & $B_z/B_{\rm rms}$ & 4.74 & 15.26 & 12.43 \\
SN2\_NID & $v_z/v_{\rm rms}$ & 35.51 & 16.85 & 3.81 \\
SN2\_NID & $B_z/B_{\rm rms}$ & 14.05 & 4.71 & 7.92 \\
\bottomrule
\end{tabularx}
\end{table}

Thus, despite the substantial differences in the hot phase volume-filling fractions ($\langle f_{V}^{\rm h}\rangle\approx 0.12$ in SN2\_HR and $\approx 0.60$ in SN2\_NID), both runs exhibit qualitatively similar phase-dependent velocity statistics, with the hot gas displaying the most extended high-velocity tails in $v/\vrms$ and broad, non-Gaussian tails in $v_{z}/\vrms$.

\begin{figure}[H]

\includegraphics[width=\textwidth]{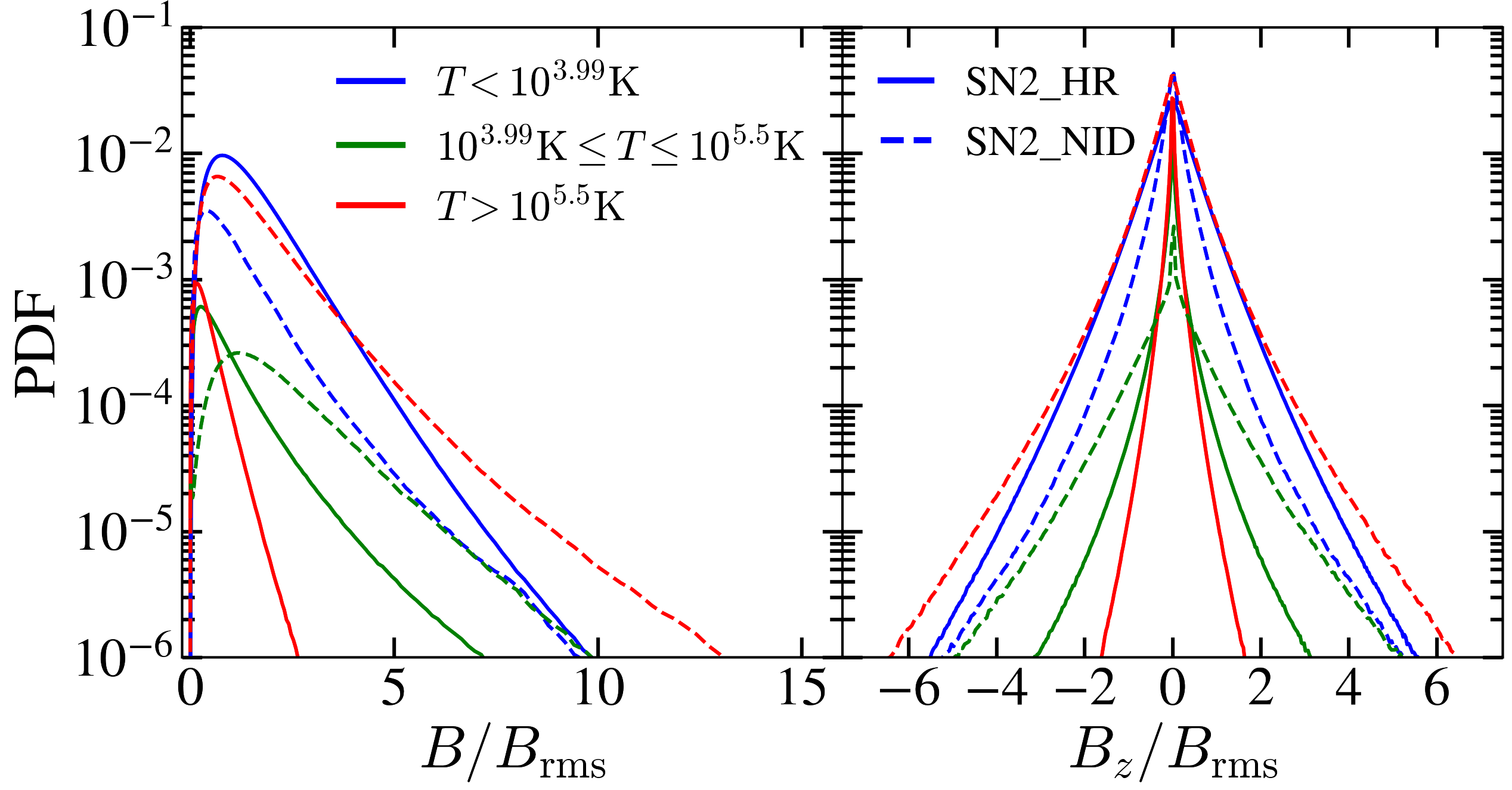}
\caption{Corresponding PDF of $B/\brms$ (\textbf{left}) and $B_{z}/\brms$ (\textbf{right}).}
\label{fig:nid_bbz_phases}
\end{figure}

The corresponding PDFs of $B/\brms$ and $B_{z}/\brms$ {for SN2\_HR and SN2\_NID} are shown in the left and right panels of Figure \ref{fig:nid_bbz_phases}. The magnetic-field statistics likewise show a pronounced dependence on the thermal phase, with noticeable differences between the two runs. In SN2\_HR, we find that the cold phase has the highest probability density over a broad range of field strengths, with its distribution extending up to $B/\brms$$\sim$$10$. On the other hand, the distribution extends up to $B/\brms$$\sim$$7$ in the 
warm phase, and is considerably narrower in the hot phase, falling rapidly beyond 
$B/\brms$$\sim$$3$. However, SN2\_NID exhibits a substantially broader distribution in the hot phase. At intermediate-to-high field strengths, for example $B/\brms\sim5$, the hot phase (red curve) has the highest probability density, followed by the cold and warm phases. Furthermore, the hot-phase distribution extends beyond $B/\brms>10$, whereas the cold and warm phases exhibit tails only up to $B/\brms$$\sim$9--10. The broad magnetic 
field distribution in the hot phase is consistent with its dominant volume filling factor and the highly intermittent turbulent motions revealed by the velocity PDFs. In contrast, the cold phase, while exhibiting strong local magnetic-field amplification through compression and flux freezing, contributes a smaller fraction of the volume-weighted statistics despite containing 
the largest mass fraction. The warm phase shows the narrowest distribution, suggesting comparatively weaker magnetic fluctuations. 

The PDFs of $B_{z}/\brms$, shown in the right panel, exhibit similar phase-dependent behaviour. In both runs, the distributions are approximately symmetric about zero and are non-Gaussian in nature. In particular, we find that the cold phase shows extended tails, extending up to $B_{z}/\brms$$\sim$$5$, whereas the hot-phase distribution is considerably narrower, extending only up to $B_{z}/\brms$$\sim$$2$. In SN2\_NID, the hot phase shows more extended tails compared to the cold and warm phases, extending up to $B_{z}/\brms$$\sim$$6$. This implies stronger intermittency in the field fluctuations. The excess kurtosis values listed in Table \ref{tab:nid_kurt_phase} further quantify these non-Gaussian distributions. In SN2\_HR, we obtain the largest excess kurtosis occurs in the warm phase ($\kappa_{\rm w}$$\sim$$15$), followed by the hot ($\kappa_{\rm h}$$\sim$$12$) and cold ($\kappa_{\rm c}$$\sim$$5$) phases. However, SN2\_NID exhibits the largest excess kurtosis in the cold phase ($\kappa_{\rm c}$$\sim$$14$), followed by the hot ($\sim$$8$) and 
warm ($\sim$$5$) phases.

The close correspondence between the velocity and magnetic PDFs indicates that the intermittent magnetic structures arise from the underlying SN-driven turbulent velocity field. The persistence of these non-Gaussian 
distributions in the presence of explicit viscosity and resistivity reinforces the fact that magnetic intermittency is a robust physical outcome of SN-driven turbulence rather than a consequence of ideal flux freezing.

\subsection{Power Spectra and Characteristic Length Scales}
\label{sec:nid_pspec_scales}

\begin{figure}[H]
    
    \includegraphics[width=0.8\textwidth]{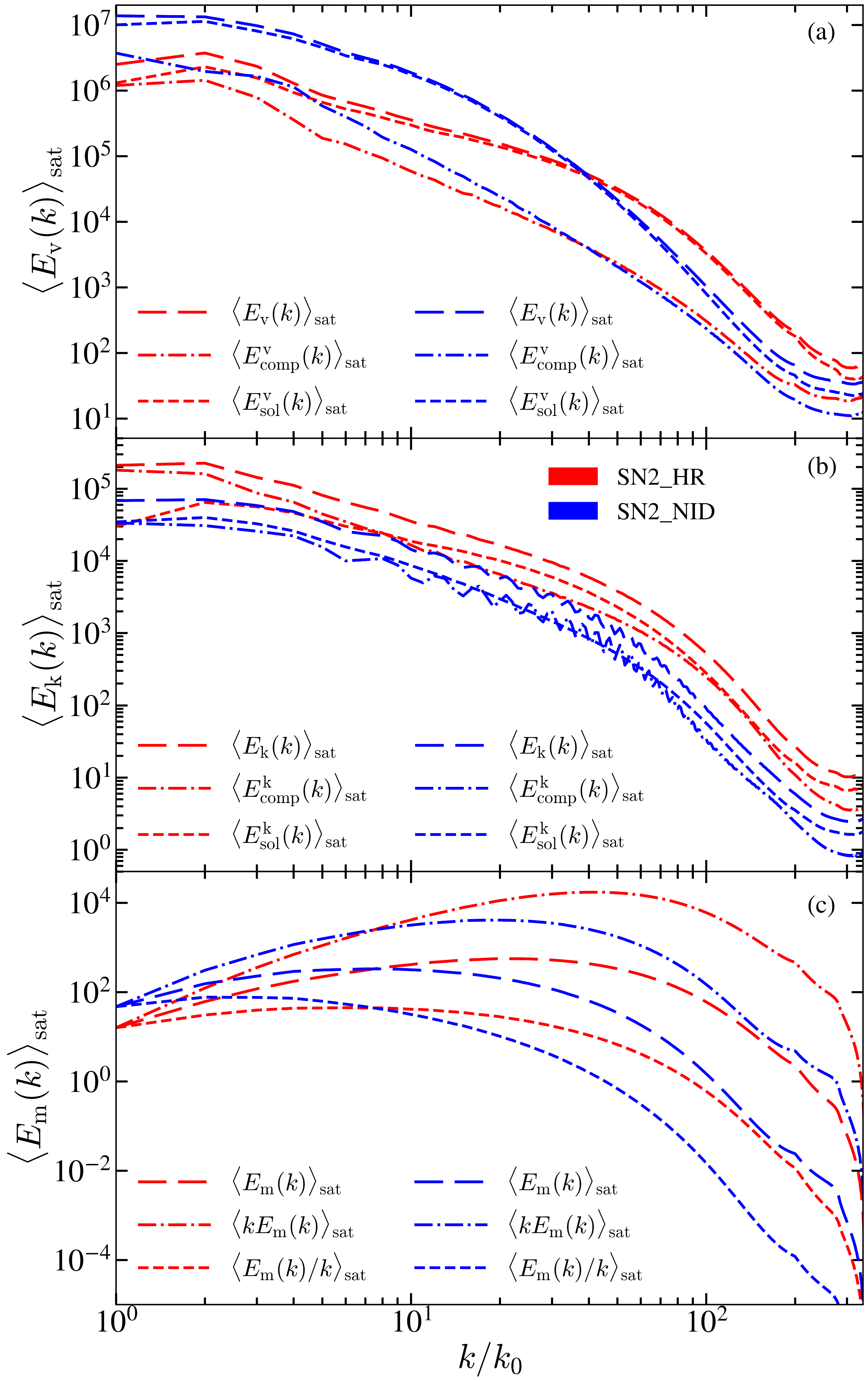}
    \caption{Comparison of the time-averaged power spectra from the higher-resolution ideal (SN2\_HR; red) and non-ideal (SN2\_NID; blue) MHD simulations during the saturated phase of magnetic-energy evolution. Panels (\textbf{a},\textbf{b}) show the velocity spectra, $E_{\rm v}(k)$, and density-weighted kinetic-energy spectra, $E_{\rm k}(k)$, respectively, 
    along with their corresponding solenoidal and compressive components. Panel (\textbf{c}) shows the magnetic-energy spectra, $E_{\rm m}(k)$, together with $kE_{\rm m}(k)$ and $E_{\rm m}(k)/k$. The wavenumber is normalised by $k_0=2\pi/L$, where $L=256\pc$.}
    \label{fig:nid_ps}
\end{figure}

In Figure \ref{fig:nid_ps}, we show the time-averaged power spectra of the velocity, density-weighted kinetic energy, and magnetic energy for SN2\_HR (red curves) and SN2\_NID (blue curves), computed using snapshots from the saturated regime. In what follows, we highlight the salient features of these spectra.

Panel (a) shows the spectra of $E_{\rm v}(k)$ (long dashed), along with their solenoidal (dashed) and compressive (dash dotted) contributions. For SN2\_HR (red curves), $E_{\rm v}(k)$ peaks at $k/k_0$$\sim$$2$. Over the range $4 \lesssim k/k_{0} \lesssim 30$, $E_{\rm v}(k)$ exhibits an approximate power law scaling $E_{\rm v}(k)\propto k^{\alpha}$ with $\alpha = -1.26\pm 0.007$. We find that $E^{v}_{\rm sol}(k)$ exceeds $E^{v}_{\rm comp}(k)$ on most scales, except for the largest scale of $k/k_{0}$$\sim$$1$. This is also supported by the 
fact that $\langle \chi^{v}_{\rm sol}\rangle \approx 0.77\pm0.11$, which suggests that the velocity field is predominantly solenoidal. Using $\vrms$$\sim$$37\kms$ and $\ell_{\rm out}$$\sim$$128\pc$, we obtain $\langle\omega'_{\rm rms}\rangle \approx 41\pm 20$. In SN2\_NID (blue curves), $E_{\rm v}(k)$ also peaks at $k/k_{0}$$\sim$$2$, but has a substantially higher amplitude than its ideal counterpart at low wave numbers. Similar to SN2\_HR, an approximately power-law range is discernible over $4\lesssim k/k_{0}\lesssim 15$ with $\alpha \approx -1.51 \pm 0.03$, suggesting a somewhat narrower possible inertial range 
compared to the ideal run. In this case, we find that $E^{v}_{\rm sol}(k)$ dominates over $E^{v}_{\rm comp}(k)$ across the entire range of resolved wave numbers. This is further supported by the high solenoidal fraction, $\langle\chi^{v}_{\rm sol}\rangle\approx 0.9\pm0.05$, indicating that most of the turbulent energy is contained in solenoidal modes. We further 
obtain $\langle\omega'_{\rm rms}\rangle \approx 30 \pm 13$, adopting $\ell_{\rm out}\sim 171\pc$ and $\vrms\sim 71\kms$.

In panel (b) we show the corresponding spectra of $E_{\rm k}(k)$ (long dashed), together with their solenoidal (dashed) and compressive (dash dotted) contributions. In SN2\_HR, $E_{\rm k}(k)$ peaks at $k/k_{0}$$\sim$$1$--$2$ and develops an inertial range in the wave number range $k/k_{0}$$\sim$3--30. Over this range, power-law fit $E_{\rm k}(k) \propto k^{\beta}$ 
yields $\beta = -1.2\pm 0.008$. Comparing the spectra of $E^{k}_{\rm sol}(k)$ and 
$E^{k}_{\rm comp}(k)$, we find that the compressive contribution dominates over the solenoidal contribution at relatively small wave-numbers ($k/k_0\lesssim 8$), corresponding to spatial scales $\gtrsim 32\pc$, while $E^{k}_{\rm sol}(k)$ becomes dominant at higher wave numbers. This reflects the predominantly compressive nature of SN driving, which generates expanding shocks and converging/diverging flows through the evolution and interaction of SN remnants. 
At smaller scales (i.e., $k/k_{0} \gtrsim 8$), the dominance of solenoidal contribution may be associated with vorticity generation through shock interactions and the inhomogeneous multiphase medium. The volume averaged $\langle \chi^{k}_{\rm sol}\rangle \approx 0.47\pm 0.07$, 
lower than $\langle\chi^{v}_{\rm sol}\rangle$ obtained with the un-weighted velocity spectra. In contrast, SN2\_NID has a lower amplitude of $E_{\rm k}(k)$ at the largest scales with an approximate power-law scaling over $k/k_{0}$$\sim$3--20 with $\beta\approx-1.26\pm0.04$. Moreover, the solenoidal and 
compressive contributions to $E_{\rm k}(k)$ are comparable over a broad range of wave numbers. This is also reflected in $\langle \chi^{k}_{\rm sol}\rangle \approx 0.57\pm 0.15$, implying near equal contribution from solenoidal and compressive components to $E_{\rm k}(k)$. Interestingly, we find the presence of small fluctuations in $E_{\rm k}(k)$ over intermediate wave numbers ($10\lesssim k/k_0\lesssim 60$), which are particularly prominent in $E^{k}_{\rm comp}(k)$, while $E^{k}_{\rm sol}(k)$ is comparatively smooth. This could arise due to density enhancements associated with SN-driven shocks and compressed shells, 
together with the corresponding compressive motions. Similar wiggles in the compressive velocity spectra of SN-driven turbulence have also been reported by \citet{Padoan+16a} in connection with expanding SN remnants. However, in the present case, the fluctuations are more pronounced in $E_{\rm k}(k)$ than in the corresponding velocity spectrum.  Thus, the contrasting behaviour of $E_{\rm v}(k)$ and $E_{\rm k}(k)$ once again highlights the importance of density weighting in a multiphase medium, where regions contributing strongly to the volume-weighted velocity statistics need not contribute proportionately to the 
kinetic energy spectrum.

Finally, in panel (c), we show the spectrum of $E_{\rm m}(k)$, together with $kE_{\rm m}(k)$ and $E_{\rm m}(k)/k$. In SN2\_HR, the peak of $E_{\rm m}(k)$ is at $k/k_{0}$$\sim$$20$, corresponding to a physical scale $\sim$$13\pc$. On the other hand, the spectra of $kE_{\rm m}(k)$ which represents the magnetic energy contained per logarithmic interval in wavenumber peaks at $k/k_{0}$$\sim$$40$, i,e, on a physical scale of $\sim 6\pc$. This suggests that the dominant 
contribution to magnetic energy comes from scales substantially smaller than the outer scale of turbulence. The peak of $E_{\rm m}(k)/k$, however, lies at smaller $k/k_{0}$$\sim$2--3. Similar behaviour is obtained in SN2\_NID, where $E_{\rm m}(k)$ peaks at $k/k_{0}$$\sim$$8$, corresponding to a physical scale of $\sim$$32\pc$, indicating that the amplified magnetic field contains significant 
power at intermediate scales. The spectra of $kE_{\rm m}(k)$ peaks at $k/k_{0}$$\sim$$20$, while $E_{\rm m}(k)/k$ peaks closer to the turbulence driving scale. It is worthwhile to note that the features obtained in these spectra are similar to what is obtained in isothermal simulations 
of fluctuation dynamos in driven turbulence (e.g., see \citep{SBS21}). We obtain $\langle\ell_{\rm int}^{V}/\ell_{\rm int}^{M}\rangle$$\sim$$6.0\pm1.3$ for SN2\_HR, compared to $\sim$$3\pm 0.5$ for SN2\_NID. Thus, the magnetic integral scale remains smaller than the velocity integral scale in both runs, although the separation between these scales is smaller in the non-ideal run.

Together with the intermittent PDFs of $B/\brms$ and $B_z/\brms$, these spectral 
properties demonstrate that the magnetic structures arise from the combined 
action of large-scale SN-driven forcing and solenoidal turbulent motions. 


\section{Discussion and Conclusions}
\label{sec:conclude}

In this work, we have investigated the amplification and statistical properties of magnetic fields in supernova (SN)-driven turbulence using three-dimensional MHD simulations of a radiatively cooling, multiphase interstellar medium, spanning parsec and sub-parsec resolutions. To this end, we developed an SN feedback implementation within the PLUTO framework incorporating localised energy and mass injection together with a time-dependent non-equilibrium radiative cooling prescription. Our study comprises five ideal MHD simulations at resolutions of $1\pc$, spanning a wide range of SN rates and including a model with a higher initial ambient density, together with two higher-resolution simulations at $0.64\pc$, one in the ideal-MHD limit and the other including explicit viscosity and magnetic resistivity. This allows us to systematically examine the effects of SN driving, ambient density, numerical resolution, and explicit dissipation on the evolution of magnetic energy, the thermal phase structure, and the statistical and scale-dependent properties of the velocity and magnetic fields. Although these local simulations do not include vertical stratification, galactic rotation, or large-scale disk dynamics, they provide a controlled framework and a useful baseline for understanding magnetic fields generated solely by SN-driven turbulence in a radiatively cooling multiphase ISM. In what follows, we summarise and discuss the important findings of our work. 

\begin{itemize}

\item In all simulations, SN activity leads to a sustained turbulent steady state that efficiently amplifies initially weak magnetic field to eventual saturation. With increasing SN rate at fixed ambient density (SN1--SN4), both the saturated $e_{\rm k}$ and $B_{\rm rms}$ increase, with the latter rising from $\sim$$0.2\mkG$ to $\sim$$0.6\mkG$. The denser SN5 run, despite having the same volumetric SN rate as SN4, attains the highest saturated field strength of 
($\sim$$1\mkG$), demonstrating that the ambient density also influences the saturation level. Nevertheless, the magnetic energy remains below equipartition in all runs, with $e_{\rm m}/e_{\rm k}$ typically of $O(10^{-2})$. Interestingly, we find that the early exponential growth of $e_{\rm m}$ cannot be characterised by a single growth rate, with SN1--SN2 exhibiting distinct growth intervals and SN3--SN5 showing more irregular amplification histories. Such a behaviour is qualitatively consistent with the erratic magnetic energy growth reported by \citet{Gent+21}. Although the early growth rate increases from SN1 to SN2, its dependence on SN rate is not monotonic across all runs. For the adopted values of $\nu$ and $\eta$, corresponding to $\Pm = 5$, magnetic amplification and saturation also persist in the higher-resolution non-ideal run SN2\_NID, with $e_{\rm m}/e_{\rm k}$$\sim$$0.02$ and $\langle B_{\rm rms}\rangle_{\rm sat}=0.27\pm0.04\mkG$.

\item At low and intermediate SN rates, the simulations exhibit a multiphase 
structure consisting of isolated and interacting SN remnants embedded within warm 
gas, consistent with previous numerical studies of SN-regulated ISM turbulence 
\citep{AB05, JM06, Hill+12, Gatto+15}. Increasing the SN rate drives the transition from a multiphase ISM to a hot, volume-filling medium, consistent with 
previous studies of SN-regulated ISM turbulence (e.g., \citep{KO15a}). 
This is further facilitated by the periodic boundaries that prevent the escape of the hot gas through the computational domain. While the hot gas occupies $\gtrsim 95\%$ of the volume in SN4 and SN5, the cold and warm phases persist as dense structures embedded within the hot background. Interestingly, the density PDFs of the cold phase remain remarkably similar across all five runs, despite nearly two orders of magnitude variation in the SN rate. This suggests that increasing SN activity primarily regulates the amount and filling factor of cold gas, without substantially altering its normalised 
density distribution. Furthermore, SN2 at $256^{3}$ and SN2\_HR at $400^{3}$ yield comparable $\langle f_{V}\rangle$ and $\langle f_{M}\rangle$ for all three phases, with $\langle f_{V}^{\rm h}\rangle$$\sim$$0.10\pm0.08$ and 
$\sim 0.12\pm0.08$, respectively. Thus, the thermal phase structure of the fiducial ideal-MHD runs are reasonably converged over the resolutions considered here. On the other hand, SN2\_NID exhibits a substantially larger $\langle f_{V}^{\rm h}\rangle$$\sim$$0.60$, while the cold gas continues to dominate 
the mass budget with $\langle f_{M}^{\rm c}\rangle$$\sim$$0.98$.

\item A key result of our work concerns the evolution of velocity and magnetic field statistics with increasing SN activity. The PDFs of $v/\vrms$ and $B/\brms$ exhibit broadly log-normal behaviour in SN1--SN3, but show noticeable departures in the strongly driven runs SN4 and SN5, with extended tails corresponding to rare, extreme fluctuations (see Figures \ref{fig:pdfs_vel} and
\ref{fig:pdfs_mag}). For example, PDFs of $B/\brms$ extend to $\sim$30--40 in the cold gas, albeit with low probabilities. In addition, the PDFs of $v_{z}/\vrms$ and $B_{z}/\brms$ are non-Gaussian with heavy tails. Interestingly, the excess kurtosis of $v_{z}/\vrms$ decreases from $\kappa$$\sim$10--20 in SN1--SN3 to $\sim$6--7 in SN4--SN5, whereas that of $B_{z}/\brms$ increases from $\sim$5--21 to $\sim$140--200. Thus, stronger SN activity produces substantially more intermittent magnetic-field components, even as the velocity components become statistically less intermittent. The phase-wise PDFs of $B_{z}/\brms$ shown in Figure \ref{fig:pdfs_bz_phases} further reveal that the hot gas contains the bulk of the volume-filling magnetic field, whereas the strongest fields occur preferentially in rare cold and warm structures, particularly in SN4 and SN5. In both SN2\_HR and SN2\_NID, the hot phase exhibits the broadest velocity distributions and most extended high-velocity tails. However, PDFs of $B/\brms$ shown in Figure \ref{fig:nid_bbz_phases} reveal a contrasting phase dependence. In SN2\_HR, it is cold phase that exhibits the broadest distribution of strong magnetic fields. However, in SN2\_NID the hot phase develops a substantially more extended tail, reaching $B/\brms >10$ values. The non-Gaussian nature of $v_{z}/\vrms$ and $B/\brms$ seen in the lower resolution runs is also evident in these higher-resolution runs. 

\item Analysis of power spectra reveal that increasing SN activity influences both kinetic and magnetic energy spectra, while substantially altering the nature of turbulence. While $E_{\rm v}(k)$ exhibits an approximately $k^{-2}$ scaling in SN4--SN5, the $E_{\rm k}(k)$ spectra are closer to $k^{-5/3}$. This highlights the importance of density fluctuations in a multiphase medium. The Helmholtz decomposition shows predominantly solenoidal turbulence in SN2--SN3 with $\langle\chi^{v}_{\rm sol}\rangle\simeq$ 0.72--0.73, consistent with earlier 
studies of SN-driven turbulence by \citet{Balsara+04} and \citet{Padoan+16a}, who found that SN driving can generate substantial solenoidal motions despite its predominantly compressive nature. In fact, \citet{Balsara+04} found that solenoidal motions carry more kinetic energy than compressive motions, highlighting the importance of shock interactions in generating vortical turbulence. The transition to compressive dominance in SN4--SN5 with 
$\langle\chi^{v}_{\rm sol}\rangle\simeq$ 0.12--0.13 is accompanied by a decrease in $\langle\omega'_{\rm rms}\rangle$ from $\sim$47--55 to $\sim$9. 
Despite these differences, the characteristic scale containing most of the magnetic energy remains concentrated on scales $\sim6$--$10\pc$, substantially smaller than $\ell_{\rm out}$$\sim$64--171$\pc$, with $\langle\ell^{V}_{\rm int}/\ell^{M}_{\rm int}\rangle\simeq$ 5--7. The higher-resolution SN2\_HR and SN2\_NID runs further reveal predominantly solenoidal velocity fields with $\langle\chi^{v}_{\rm sol}\rangle \simeq 0.77$ and $0.90$. 
However, density weighting reduces these fractions to 
$\langle\chi^{k}_{\rm sol}\rangle \simeq 0.47$ and $0.57$, respectively. Their spectra of $kE_{\rm m}(k)$ peak at $\sim$6 and $\sim$13$\pc$, with corresponding 
$\langle\ell^{V}_{\rm int}/\ell^{M}_{\rm int}\rangle \simeq 6$ and $3$, respectively. Therefore, despite differences in SN rate, solenoidal--compressive balance, and explicit dissipation, magnetic fields remain organised on scales smaller than those of the turbulent velocity field, similar to what is obtained in isothermal simulations of fluctuation dynamos in driven turbulence \citep{SS24,NSV26}. 

\end{itemize}

In a nutshell, the exponential growth and subsequent saturation of the magnetic
energy, the persistent separation between the velocity and magnetic integral scales, the generation of vortical motions and solenoidal turbulence, magnetic intermittency, and the robustness of these properties in non-ideal limits appears characteristically similar to the properties of Fluctuation dynamos seen in isothermal simulations. It points to the fact that magnetic field amplification in the compressible, multiphase ISM is likely to involve the combined effects of random stretching and compression \citep{SF21a, SS24, NSV26}. However, apart from comparing magnetic energy growth rates with enstrophy $|\omega|^{2}$ \citep{Gent+23}, a definitive identification of the relative roles of vortical stretching, baroclinic effects, and how these compete with random 
stretching and compression of field lines in the different phases is necessary 
to pinpoint the agents that play a decisive role in magnetic field amplification and saturation. This will require careful analyses of the magnetic energy budget together with the evolution of the equation for enstrophy. We defer such diagnostics to a future work. 

The present study, based on local, periodic-box simulations, neglects important processes operating in galactic disks, including vertical stratification, differential rotation, galactic shear, and disk--halo circulation through outflows and fountain flows. A natural next step is therefore to extend the present work to vertically stratified disk simulations, where
the interplay between stellar feedback and global disk dynamics can be investigated in a more realistic setting. Of particular relevance is the fact that gravitational instabilities constitute an additional source of turbulence in gas-rich, actively star-forming galaxies \citep{WMN02, Bour+10, GKF15, KB16, SSO16}. In this context, it will be interesting to explore how SN feedback together with gravitational instabilities influence the growth, saturation, and statistical properties of magnetic fields. Such simulations are essential to help establish the relative roles of SN-driven and gravity-driven turbulence, thereby providing a more direct connection between local magnetic-field amplification and the magnetic properties of galaxies.

\vspace{6pt} 


\authorcontributions{A.U.N.: Conceptualization, methodology, software, validation, formal analysis, visualization, investigation, writing---original draft preparation. S.S.: Conceptualization, methodology, investigation, writing---original draft, review and editing, supervision. All authors have read and agreed to the published version of the manuscript.}

\funding{This research did not receive any external funding.}

\dataavailability{The simulation data used in this study is available from the authors upon reasonable request.} 

\acknowledgments{
A.N and S.S thank both reviewers for a thorough reading of the manuscript and providing detailed comments that has helped to improve the clarity and presentation of the results. A.N and S.S acknowledge the use of the High Performance Computing resources made available by the Computer Centre of IIA. S.S further acknowledges discussions with Evan Scannapieco on the scaling relations presented in this work. We also thank  Dipanjan Mukherjee for sharing the tabulated NEQ cooling function.
This research made use of h5py \citep{hdf5}, Jupyter \citep{jupyter},  Matplotlib \citep{matplotlib}, Numpy \citep{numpy_nature}, pandas \citep{Pandas, mckinney2010}, PLUTO \citep{Mignone+07}, PyVista \citep{pyvista}, Scipy \citep{scipy}, and VisIt \citep{Visit}.
}

\conflictsofinterest{The authors declare no conflicts of interest.} 

\abbreviations{Abbreviations}{%
The following abbreviations are used in this manuscript:\\

\noindent 
\begin{tabular}{@{}ll}
MHD & Magnetohydrodynamic \\
ISM & Interstellar Medium \\
SN & Supernova \\
PDF & Probability Distribution Function \\
NEQ & Non-Equilibrium \\
ST & Sedov--Taylor \\
HLLD & Harten--Lax--van Leer Discontinuities \\
CT & Constrained Transport \\
UCT\_HLLD & Upwind Constrained Transport Harten--Lax--van Leer Discontinuities \\
CFL & Courant--Friedrichs--Lewy \\
RK3 & Third-Order Runge--Kutta \\
WNM & Warm Neutral Medium \\

\end{tabular}
}

\appendixtitles{yes} 
\appendixstart
\appendix
\section[\appendixname \thesection]{Evolution of a Supernova Remnant in a Homogeneous Medium}
\label{appen:sn_evolve}

Understanding the evolution of an individual SN is essential for estimating SN--SN interactions and the onset of turbulence in the ISM. The evolution of a SN remnant proceeds through three main stages: the free-expansion phase, the Sedov--Taylor (ST) phase, and the snowplough phase. Shell formation occurs at the transition between the ST and snowplough phases and is particularly important because it determines the momentum transferred to the surrounding ISM. Following \citet{CA82} and \citet{KO15a}, 
the shell formation time, $t_{\rm sf}$, is given by
\begin{align}
\label{eq:t_shell}
    t_{\rm sf} =\, & Z^{5/6\alpha+11} E_{51}^{2(1+\alpha)/6\alpha+11}
    n_0^{-(2\alpha+7)/6\alpha+11} \nonumber \\
    & \times \left[ \left(\frac{6}{5}(1+\alpha)\right)^{5/6\alpha+11}
    + \left(\frac{6}{5}(1+\alpha)\right)^{-6(1+\alpha)/6\alpha+11}\right],
\end{align}
where
\EQ
Z = \dfrac{2.3\,k_B\,10^{6}\K}{1.2(\gamma+1)C} \,
(9.4608\times10^{11}\s)^{6/5(1+\alpha)}.
\EN

\textls[-15]{Here, $E_{51}$ is the injected SN energy in units of $10^{51}\erg$, $n_0$ is the ambient number density, $k_B$ is the Boltzmann constant, and $\gamma$ is the adiabatic index. The cooling function is approximated as a power law, $\Lambda = C(T/10^6)^{-\alpha}$. For the NEQ cooling curve shown in 
Figure \ref{fig:NEQcool},} a fit over the range $10^{5.2}\K \leq T \leq 10^{7.2}\K$ yields $C = (2.3\pm0.04)\times10^{-23}\erg\,\s^{-1}\,\cm^{3}$ and $\alpha = 0.595\pm0.014$. Substituting these values into Equation (\ref{eq:t_shell}) gives
\EQ
t_{\rm sf} = 1.14 \times 10^{5}\,\yr\,
E_{51}^{0.22} n_0^{-0.56}.
\label{KO_t_sf}
\EN

Using the shell formation scalings from \cite{DW97, Blondin+98, P01, Draine11}, the corresponding shell radius, velocity, swept-up mass, and temperature are
\EQA
    R_{\rm sf} &\approx& 35.5\,E_{51}^{5/17}\,n_0^{-7/17}\pc \label{KO_R_sf}\\
    V_{\rm sf} &\approx& 122\,E_{51}^{1/17}\,n_0^{2/17}\kms \label{KO_V_sf}\\
    M_{\rm sf} &\approx& 3\times10^{3}\,E_{51}^{15/17}\,n_0^{-4/17}\msol \label{KO_M_sf}\\
    T_{\rm sf} &\approx& 2\times10^{5}\,E_{51}^{2/17}\,n_0^{4/17}\,{\rm K}. \label{KO_T_sf}
\ENA

To model a single SN, we initialize a homogeneous ISM in pressure equilibrium with number density $n_0=1\,\cmn$ and temperature $10^4\,\K$. The explosion is triggered by injecting thermal energy $E_{\rm inj}=10^{51}\,\erg$ and ejecta mass 
$M_{\rm inj}=3\,M_\odot$ within a spherical region of radius $R_{\rm inj}$ centered in the cartesian domain.

\begin{figure}[H]
    \includegraphics[width=\linewidth]{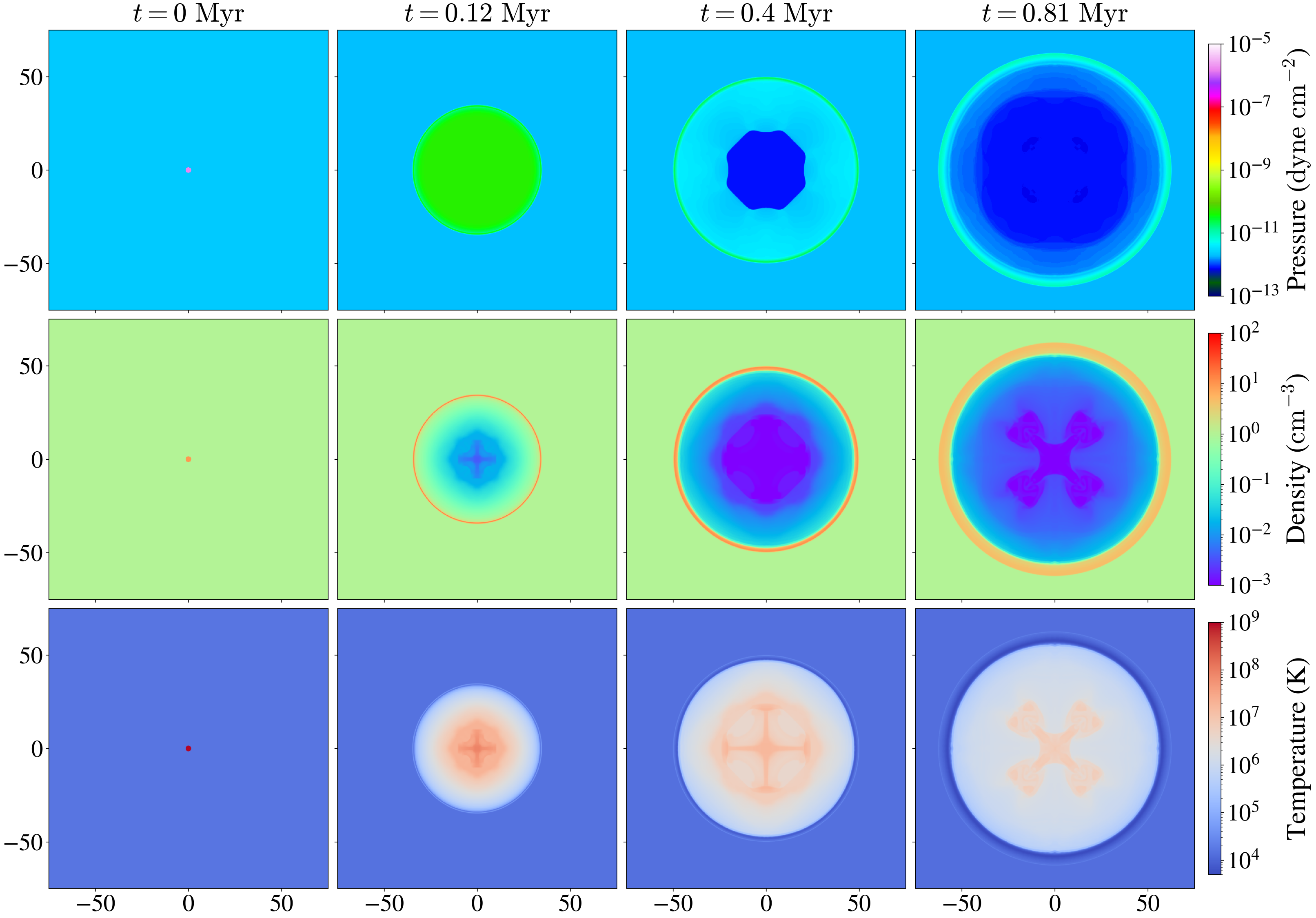}
    \caption{2D slice in the $x-z$ plane of reference run with a $\Delta = 0.25\pc$ and 
    $r_{\rm inj} = 1.5\pc$ showing the evolution of a SN remnant in a non-magnetized case.}
    \label{fig:RR_slice}
\end{figure}

Figure \ref{fig:RR_slice} illustrates the evolution of a single SNR in a homogeneous, non-magnetised ISM. The explosion initially produces a hot, high-pressure cavity that drives a strong shock into the surrounding medium. As the remnant expands through the ST phase, the interior remains hot and under-dense while a dense shell of swept-up material forms at the shock front. Once radiative losses become significant, the remnant enters the pressure-driven snowplough phase, leading to rapid shell compression and a decline in the interior pressure. The density and temperature maps reveal the emergence of small-scale structures within the remnant at later times, arising from hydrodynamic instabilities associated with shell formation and cooling. The resulting hot 
cavity surrounded by a thin, dense shell, together with the shell-formation epoch and overall radial evolution, are in excellent agreement with the classical models of \citet{Cioffi+88, DW97, Blondin+98} and the high-resolution simulations of \citet{KO15a} and \citet{BGMB16}.

\begin{figure}[H]
    
    \includegraphics[width=\linewidth]{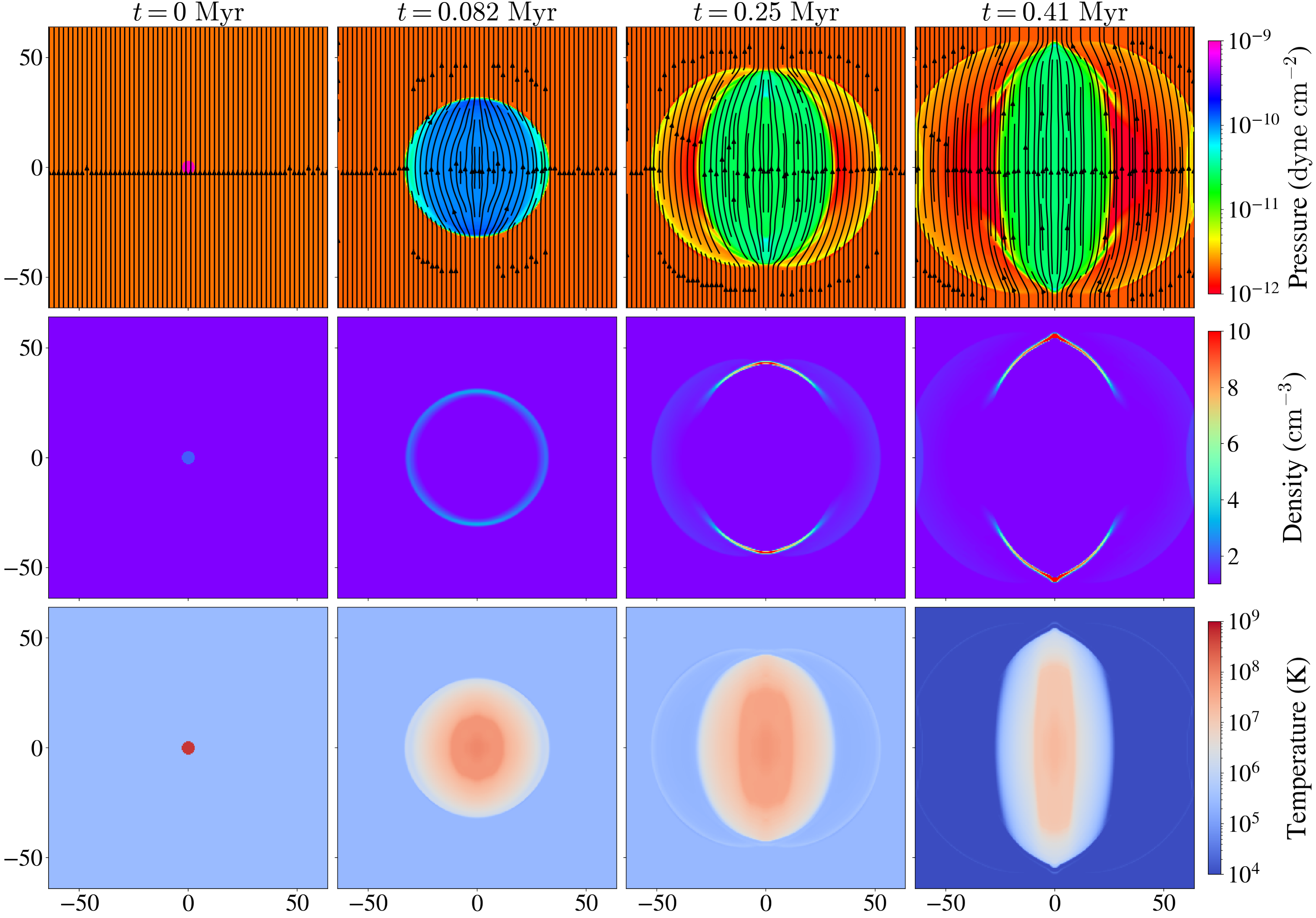}
    \caption{2D slice in the $x-z$ plane of reference run with a $\Delta = 0.25\pc$, 
    $r_{\rm inj} = 3 \pc$ and $\beta = 0.1$ showing the evolution of a SN 
    remnant in a magnetized case. The black lines with arrows in the top row show the in-plane magnetic field.}
    \label{fig:Mag_SN}
\end{figure}

To examine the effects of magnetic fields, Figure \ref{fig:Mag_SN} shows the evolution of an SNR expanding into a medium threaded by an initially uniform magnetic field with plasma $\beta=0.1$. The remnant initially expands nearly spherically, but as it sweeps up ambient material, the magnetic field lines are bent and compressed. The resulting magnetic tension introduces strong anisotropy, causing the remnant to expand preferentially along the field direction and become increasingly elongated. Compression of the field perpendicular to the background field enhances the magnetic pressure, suppressing expansion and 
promoting the formation of dense, magnetically confined shells. At later times, the remnant develops a pronounced bipolar morphology aligned with the magnetic field. This demonstrates that in low-$\beta$ environments, magnetic forces can dominate over thermal pressure in determining the large-scale evolution of SNRs.

\unskip

\begin{figure}[H]
  
\includegraphics[width=0.8\linewidth]{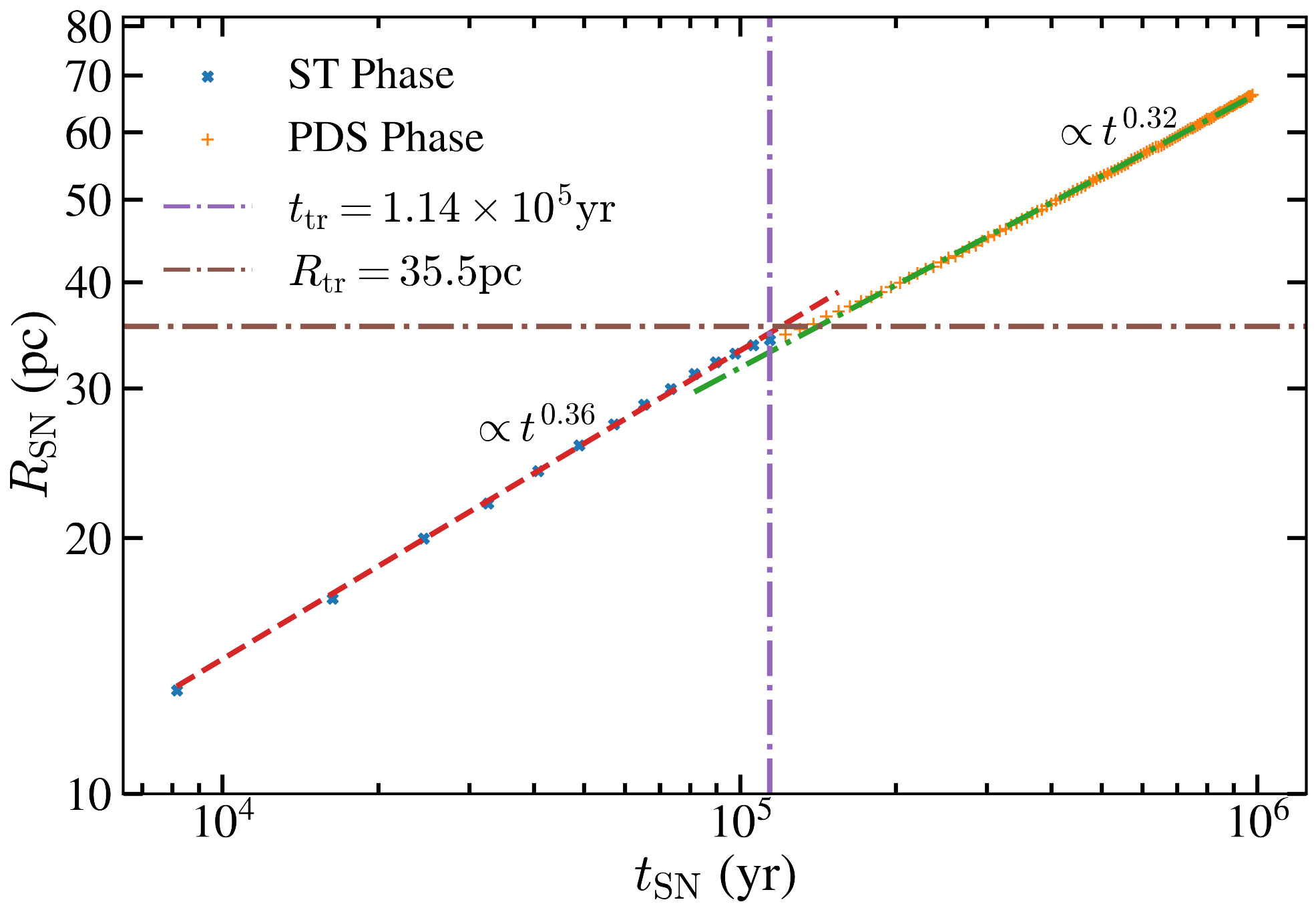}
\caption{Evolution of the radius of a single SN remnant expanding into a 
homogeneous, non-magnetised medium. The horizontal, dash-dotted brown line 
shows the radius measured from the simulation, while the vertical dash-dotted 
magenta line marks the theoretically predicted shell-formation time, $t_{\rm sf}=1.14\times10^{5}\,\yr$, 
corresponding to a shell-formation radius of $R_{\rm sf}=35.5\,\pc$. The remnant 
follows the expected ST expansion at early times and transitions to the 
pressure-driven snowplough phase after shell formation, in good agreement with 
the theoretical evolution. The red dash and green dash-dotted lines indicate 
power-law fits to the simulated radius before and after shell formation, respectively.
}
\label{RR_Radius}
\end{figure}

Figure \ref{RR_Radius} shows the evolution of the SNR radius as a function of time in 
a homogeneous, non-magnetised medium. During the early Sedov--Taylor (ST) phase, 
the remnant follows the expected self-similar evolution, with $R_{\rm SN}\propto t^{0.36}$, 
in excellent agreement with the theoretical scaling of $R\propto t^{2/5}$. 
At $t_{\rm sf}\simeq1.14\times10^{5}\,\yr$, the remnant reaches the predicted shell-formation 
radius of $R_{\rm sf}\simeq35.5\,\pc$, marking the transition to the pressure-driven 
snowplough (PDS) phase. Beyond this point, the expansion slows to 
$R_{\rm SN}\propto t^{0.32}$, consistent with the expected PDS evolution 
\citep{Cioffi+88, DW97, Draine11}. The excellent agreement between the measured and 
theoretical shell-formation time, shell radius, and expansion laws demonstrates that our 
injection prescription accurately captures the evolution of an isolated SNR and the 
associated momentum transfer to the surrounding ISM.

\section[\appendixname \thesection]{Scaling Relations}
\label{appen:scaling_relations}

In this section, we derive rough estimates of the local scaling relations required to connect SN-driven turbulence to the physical conditions of the ISM. We first consider a homogeneous isotropic medium, where the turbulent properties are described by the local ambient total particle number density $n_{0}$ and volumetric SN rate $\dot{n}_{\rm SN}$. In the statistically steady state, the turbulent energy injection by SNe balances the turbulent energy dissipation rate \citep{KO09,Martizzi+15,Grete+25},
\EQ
\frac{1}{2}\rho\sigma^2\left(\frac{\sigma}{L_{\rm D}}\right)
\sim f_{\rm SN} P_{\rm fin}\dot n_{\rm SN}\sigma,
\label{turb_bal}
\EN
where $f_{\rm SN}$ is the effective momentum coupling efficiency that parametrises 
the fraction of the terminal SN momentum available for driving interstellar turbulence. 
Assuming that the driving is dominated by individual SN remnants, such that $L_{\rm D}$$\sim$$R_{\rm SN}$ 
and $\sigma$$\sim$$V_{\rm SN}$, the resulting velocity dispersion is
\EQ
\sigma \approx\frac{3}{4\pi}\left(\frac{32\pi^2}{9}\right)^{3/7}\left(\frac{P_{\rm fin}}{\rho_0}\right)^{4/7}
(f_{\rm SN}\dot n_{\rm SN})^{3/7}.
\label{vel_disp_Mar15}
\EN

Note that the assumption $L_{\rm D}$$\sim$$R_{\rm SN}$ provides an approximate estimate of the turbulent driving scale and depends on the degree of SN remnant overlap and momentum coupling. For an individual SN remnant, the momentum approaches a constant value after the onset of the momentum-conserving phase, $P_{\rm fin}\approx P_{\rm sf}=M_{\rm sf}V_{\rm sf}$, 
yielding, 
\EQ
P_{\rm fin}\approx 3.2\times10^{5}E_{51}^{16/17}n_0^{-2/17}\msol\kms .
\label{P_fin}
\EN
The ambient mass density is related to the number density through
\EQ
\rho_0=\mu n_0m_{\rm p}
\approx1.48\times10^{-2}n_0\,\msol\,\pc^{-3},
\label{rho_0}
\EN
where $\mu=0.61$ is adopted for a fully ionised ISM. Substituting Equations (\ref{P_fin}) and (\ref{rho_0}) into 
Equation (\ref{vel_disp_Mar15}) gives
\EQ
\sigma \approx 2.5\,\kms\,E_{51}^{64/119}\,n_0^{-76/119}\,\left[f_{\rm SN}\frac{\dot n_{\rm SN}}{\Myr^{-1}\kpc^{-3}}\right]^{3/7}.
\label{hom_vel_disp}
\EN
The driving scale can then be obtained by rearranging the steady-state energy balance,
\EQ
L_{\rm D}\approx\frac{\rho_0\sigma^2}{2P_{\rm fin}(f_{\rm SN}\dot n_{\rm SN})},
\EN
which gives
\EQ
L_{\rm D}\approx127\,\pc\,E_{51}^{16/119}n_0^{-19/119}\,\left[f_{\rm SN}\frac{\dot n_{\rm SN}}
{\Myr^{-1}\kpc^{-3}}\right]^{-1/7}.
\label{Hom_L_Drive}
\EN
The turbulent correlation time is therefore
\EQ
\tau=\frac{L_{\rm D}}{\sigma} \approx 50\,\Myr\,E_{51}^{-48/119}n_0^{57/119}\,\left[f_{\rm SN}\frac{\dot n_{\rm SN}}
{\Myr^{-1}\kpc^{-3}}\right]^{-4/7}.
\label{Hom_tau}
\EN

It is important to note that the relations derived above are obtained for a homogeneous and isotropic medium, where the turbulent properties are expressed in terms of local volumetric quantities, namely the ambient density $n_{0}$ and the SN rate density $\dot{n}_{\rm SN}$. To extend these results to a galactic environment, we adopt a stratified disk model and relate these local quantities to global disk properties, namely the gas surface density $\Sigma_{\rm g}$ and the SN surface rate density $\dot{\Sigma}_{\rm SN}$. This conversion is not a direct mapping between surface and volume quantities, but a closure obtained by assuming vertical hydrostatic equilibrium and that the spatial 
distribution of SN progenitors approximately follows the gas distribution.

The total surface density is $\Sigma_{0}=\Sigma_{\rm g}+\Sigma_{*}$, where $\Sigma_{*}$ 
is the stellar surface density. For simplicity, we assume $\Sigma_{\rm g} = f_{\rm g}\Sigma_{0}$, 
where  $f_{\rm g}$ is the gas fraction. Following \citet{Ostriker_2011}, the vertical weight of 
the gas disk is balanced by turbulent pressure. The mid-plane pressure can be approximated 
as
 \EQ
\rho_{0}\sigma_{z}^2 = \frac{\pi G\Sigma_{\rm g}^2}{2}(1+\zeta),
\EN
where $\sigma_{z}$ is the vertical velocity dispersion and $\zeta$ accounts for
the contribution of the stellar and dark matter gravitational potential to the
vertical restoring force. Assuming isotropic velocity dispersions, such that $\sigma_{z}^2=\sigma^2/3$ and $\rho_{0}=\mu m_{p}n_{0}$, 
the mid-plane density becomes
\EQ
n_{0} = 1.3\,\cmcube\,(1+\zeta)\,\left(\frac{\Sigma_{\rm g}}{\msol\pc^{-2}}\right)^2\,\left(\frac{\sigma}{\kms}\right)^{-2}, 
\label{n0(Sg,sz)}
\EN
and the corresponding gas scale height is
\EQ
H \simeq \frac{\Sigma_{\rm g}}{2\rho_{0}} \approx \frac{74}{1+\zeta}\frac{\sigma_{z}^2}{\Sigma_{\rm g}}\pc .
\label{H_strat}
\EN
We note that assumption of isotropic velocity dispersion is an approximation, since vertical stratification and the preferential expansion of hot gas can introduce anisotropy in an SN-driven disc. Nevertheless, it provides a simple closure for approximately relating the surface quantities of a stratified disc to the homogeneous parameters adopted in our periodic-box simulations.

We then estimate the volumetric SN rate $\dot{n}_{\rm SN}$ by assuming that the spatial distribution of SN progenitors follows the gas density distribution,
\EQ
\dot{n}_{\rm SN} \simeq \frac{\dot\Sigma_{\rm SN}}{2H} \approx 0.02\,\yr^{-1}\pc^{-3}(1+\zeta)\,
\frac{\dot\Sigma_{\rm SN}}{\yr^{-1}\pc^{-2}}\,\frac{\Sigma_{\rm g}}{\msol\pc^{-2}}\,\left(\frac{\sigma}{\kms}\right)^{-2}.
\label{nsn(SSn,Sg,sg)}
\EN

Substituting Equations (\ref{n0(Sg,sz)}) and (\ref{nsn(SSn,Sg,sg)}) into the homogeneous 
turbulence relation (Equation (\ref{vel_disp_Mar15})) gives the velocity dispersion in terms of 
the galactic surface quantities:
\EQ
\sigma\approx \,35\,\kms\,E_{51}^{0.97}\,\left(\frac{\Sigma_{\rm g}}{\msol\pc^{-2}}\right)^{-1.58}\,\left(f_{\rm SN}\frac{\dot\Sigma_{\rm SN}}{\Myr^{-1}\kpc^{-2}}\right)^{0.78}\,(1+\zeta)^{-0.4}.
\label{vel_disp_strat}
\EN
The resulting driving scale and correlation time are then 
\EQ
L_{\rm D} \approx \,1570\pc\,E_{51}^{0.72}\,\left(\frac{\Sigma_{\rm g}}{\msol\pc^{-2}}\right)^{-1.4}\,\left(f_{\rm SN}\frac{\dot{\Sigma}_{\rm SN}}{\Myr^{-1}\kpc^{-2}}\right)^{0.33}\,(1+\zeta)^{-0.54},
\label{L_Drive_strat}
\EN
and 
\EQ
\tau \approx \,44\,\Myr\,E_{51}^{-0.25}\,\left(\frac{\Sigma_{\rm g}}{\msol\pc^{-2}}\right)^{0.18}\,\left(f_{\rm SN}\frac{\dot{\Sigma}_{\rm SN}}{\Myr^{-1}\kpc^{-2}}\right)^{-0.45}\,(1+\zeta)^{-0.14}.
\label{tau_strat}
\EN

Finally, we substitute the equilibrium velocity dispersion obtained from the SN-driven turbulence model into the stratified disk relations, yielding the effective local density and the SN rate density, corresponding to a given pair of galactic parameters $(\Sigma_{\rm g},\dot{\Sigma}_{\rm SN})$:
\EQ
n_{0} \approx\,1.1\times10^{-3}\,\cmcube\,E_{51}^{-1.94}\,\left(\frac{\Sigma_{\rm g}}{\msol\pc^{-2}}\right)^{5.16}\,\left(f_{\rm SN}\frac{\dot{\Sigma}_{\rm SN}}{\Myr^{-1}\kpc^{-2}}\right)^{-1.56}\,(1+\zeta)^{1.8},
\label{n0_strat}
\EN
and 

\vspace{-24pt}
\begin{adjustwidth}{-\extralength}{0cm}
\centering 
\EQ
\dot{n}_{\rm SN}\approx\, 0.016\Myr^{-1}\kpc^{-3}E_{51}^{-1.94}\,\left(\frac{\Sigma_{\rm g}}{\msol\pc^{-2}}\right)^{4.16}\,\left(f_{\rm SN}\frac{\dot{\Sigma}_{\rm SN}}{\Myr^{-1}\kpc^{-2}}\right)^{-0.56}\,(1+\zeta)^{1.8}. 
\label{nsn_strat}
\EN
\end{adjustwidth}

For simplicity, we adopt the gas-dominated disk limit ($\zeta = 0$) when relating the local volumetric quantities to the galactic surface quantities. This corresponds to neglecting the contribution of the stellar potential to the vertical gravitational weight of the gas. While this approximation is most appropriate for high gas fraction systems, it provides a convenient 
fiducial mapping for exploring the range of ISM conditions relevant to our simulations. Moreover, we also choose $f_{\rm SN} = 1$, corresponding to the case where the injected SN momentum is efficiently transferred to the surrounding ISM.

\begin{adjustwidth}{-\extralength}{0cm}
\printendnotes[custom] 

\reftitle{References}

\PublishersNote{}
\end{adjustwidth}
\end{document}